\documentclass[journal]{IEEEtran}
\usepackage{graphicx}
\usepackage{booktabs}
\usepackage{multirow}
\usepackage{amsmath,amssymb,amsfonts}
\usepackage{makecell}
\usepackage{cite}
\usepackage{hyperref}
\usepackage{cleveref}
\hypersetup{
	colorlinks=true,
	linkcolor=blue,
	urlcolor=blue,
	citecolor=blue
}
\usepackage{colortbl}
\usepackage[dvipsnames]{xcolor}
\definecolor{bg}{HTML}{e0f1ff}
\definecolor{gy}{RGB}{235,235,235}

\begin{document}

\title{AOG-Net: Adaptive Ocean Graph Learning and Bidirectional Mamba Network for Sea Surface Temperature Forecasting}

\author{
Xiaowei Zhou, \emph{Member, IEEE,} 
Junxiang Hu, 
Yanwei Yu, 
Feng Gao, \emph{Member, IEEE}\\
Yanguo Jing, 
Junyu Dong, \emph{Member, IEEE,}
Qian Du, \emph{Fellow, IEEE}

\thanks{This work is supported in part by the National Natural Science Foundation of China under Grant 42506184, in part by the Natural Science Foundation of Shandong Province under Grant ZR2024MF020, and in part by the Key R \& D Program of Shandong Province under Grant 2025CXPT185. \emph{(Corresponding author: Feng Gao)}}
\thanks{Xiaowei Zhou, Junxiang Hu, Yanwei Yu, Feng Gao and Junyu Dong are with the State Key Laboratory of Physical Oceanography and the Faculty of Information Science and Engineering, Ocean University of China, Qingdao 266100, China.}
\thanks{Yanguo Jing is with the Institute of Business, Industry and Leadership, University of Cumbria, Carlisle CA1 2HH, UK.}
\thanks{Qian Du is with the Department of Electrical and Computer Engineering, Mississippi State University, Starkville, MS 39762 USA.}}

\markboth{IEEE Transactions on Geoscience and Remote Sensing}{}

\maketitle

\begin{abstract}

Sea surface temperature (SST) forecasting is essential for weather prediction, marine environmental monitoring, and coastal risk assessment. However, accurate SST prediction remains challenging because ocean temperature fields exhibit complex spatial correlations shaped by regional geography, ocean currents, and atmospheric conditions, as well as long-range temporal dependencies. To address these challenges, we propose an Adaptive Ocean Graph Learning and Bidirectional Mamba Network (AOG-Net) for regional SST prediction. Given historical SST observations, AOG-Net first learns an initial graph over valid ocean grids using Gaussian-kernel similarity, and then adaptively refines the graph structure through a graph spiking attention mechanism. The learned graph is used by graph convolutional layers to extract spatial representations, while a bidirectional Mamba module models temporal dependencies within the historical sequence. Finally, a decoder predicts future SST fields over the target time window. Experiments on NOAA OI-SST data from three marine areas of China, including the Bohai Sea, the East China Sea (ECS), and the South China Sea (SCS), show that AOG-Net consistently outperforms representative temporal, spatial, and spatiotemporal baselines across multiple forecasting horizons. In particular, for 15-day prediction, AOG-Net reduces MAE by up to 30.90\%, 19.38\%, and 12.44\% on Bohai Sea, ECS, and SCS datasets, respectively. Source code is publicly accessed at \url{https://github.com/DEI-OUC/AOG-Net}.
\end{abstract}


\section{Introduction}

Sea surface temperature (SST) is a key indicator of the thermal state of the upper ocean, and plays an important role in weather forecasting \cite{li26cvpr}, climate monitoring \cite{terhaar25}, marine environmental protection \cite{du24sa}, and coastal risk assessment \cite{guan2026weak}. Accurate SST forecasting can support early warning of extreme ocean-atmosphere events, fisheries management, coral reef conservation, and maritime safety \cite{cwk25tgrs}. However, SST prediction remains challenging because ocean temperature fields exhibit both long-range temporal dynamics and complex spatial interactions induced by ocean currents, monsoons, regional geography, and atmospheric conditions \cite{cui25}.

\begin{figure}
  \centering
  \includegraphics[width=0.6\linewidth]{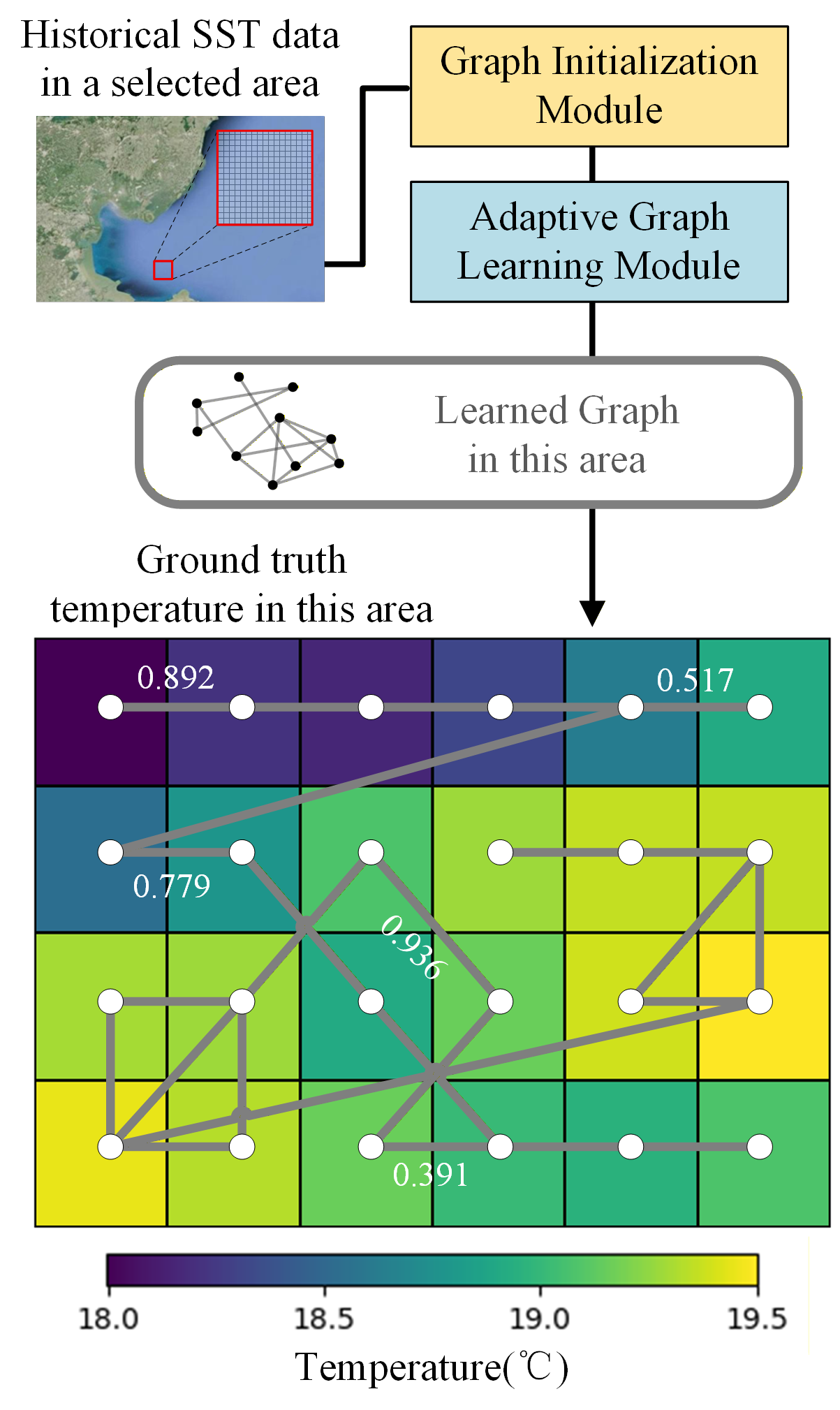}
  \caption{\textbf{Illustration of the adaptive graph learned from historical SST observations in a selected Bohai Sea region.} Each grid cell denotes a valid ocean location, and gray edges indicate learned spatial dependencies between locations, with edge weights reflecting the strength of their SST similarity. The colored background shows the corresponding ground-truth SST field, illustrating that the learned graph captures meaningful spatial structure in the temperature distribution.}
  \label{fig:G}
\end{figure}

Existing SST forecasting methods can be broadly divided into numerical models and data-driven models. Numerical models simulate ocean dynamics through physical equations, but they often require substantial domain knowledge, expensive computation, and accurate boundary conditions~\cite{shchepetkin2005regional, storto2016evaluation, pullen2017coupled}. Data-driven methods learn predictive patterns directly from historical observations and have shown strong potential in SST forecasting. Early machine learning methods are limited in modeling nonlinear spatiotemporal dependencies~\cite{xue2000enso, chen2022hybrid, lins2013prediction}, while recent deep learning methods, including recurrent neural networks, convolutional neural networks, graph neural networks, and spatiotemporal hybrid models, have achieved stronger performance by capturing temporal or spatial patterns from SST data \cite{zhang2017prediction, xiao2019spatiotemporal, zhang2021sea, peng2023enhanced, zhao2024adaptive, jiang2025stdmamba}.

Despite this progress, two key limitations remain. First, many graph-based SST forecasting methods rely on fixed spatial structures, distance-based adjacency matrices, or static graph embeddings~\cite{zhang2021sea,peng2023enhanced,yang2023higrn,zhao2024adaptive}. These predefined or weakly adaptive graphs may not fully capture region-specific dependencies among ocean grids, especially when SST variations are affected by hidden physical processes such as currents and seasonal circulation. Second, many recurrent or convolutional temporal models struggle to capture long-range dependencies efficiently, which can lead to performance degradation as the prediction horizon increases. The bidirectional Mamba model offers a suitable choice. Unlike autoregressive decoding, the bidirectional Mamba module is adopted to encode complementary temporal context from the full observed history without using any future target information. In the forward scan, each historical time step aggregates information from earlier observations, while the reverse scan provides supplementary context from later observations within the same available history. By fusing these two directional representations, the model can better capture long-range and nonstationary dependencies in SST evolution while remaining strictly within the observed historical window and not accessing future forecasting targets. Although Mamba provides an efficient framework for long-sequence modeling \cite{gu2024mamba}, existing Mamba-based SST methods mainly focus on temporal modeling and do not sufficiently exploit adaptive spatial structure learning~\cite{jiang2025stdmamba}.

To address these limitations, we propose an Adaptive Ocean Graph Learning and Bidirectional Mamba Network (AOG-Net) for SST forecasting. AOG-Net jointly models adaptive spatial dependencies and long-range temporal dynamics. Specifically, it first learns an initial graph over valid ocean grids by measuring the similarity between historical SST sequences with a Gaussian kernel. Then, a graph spiking attention mechanism \cite{wang2025graph} adaptively refines the graph structure and learns weighted spatial dependencies among ocean locations. The learned graph is further processed by graph convolutional layers \cite{kipf2016semi, ye2023graph} to extract spatial representations. Finally, a bidirectional Mamba module captures temporal dependencies within the historical sequence, enabling effective prediction over different forecasting horizons. Fig.~\ref{fig:G} provides an illustrative example of the adaptive graph learned from historical SST observations.

The main contributions of this paper are summarized as follows.
\begin{enumerate}
    \item We propose an adaptive ocean graph learning strategy that combines Gaussian-kernel graph initialization with graph spiking attention, allowing the model to learn region-specific spatial dependencies among ocean grids from historical SST observations.
    \item We develop a spatiotemporal SST forecasting framework that integrates adaptive graph learning with bidirectional Mamba, where the graph learning module captures spatial structure and the bidirectional Mamba module models long-range temporal dependencies within the historical sequence.
    \item We conduct extensive experiments on NOAA OI-SST datasets from three representative marine regions of China, including the Bohai Sea, the East China Sea (ECS), and the South China Sea (SCS). Experimental results show that AOG-Net consistently outperforms representative temporal, spatial, and spatiotemporal baselines across multiple prediction horizons.
\end{enumerate}

\section{Related Work}

\subsection{Numerical Models for SST Forecasting}

Numerical models are among the most classical and widely used approaches for SST prediction. These methods simulate the evolution of SST by explicitly describing oceanic and atmospheric physical processes based on thermodynamic and hydrodynamic equations \cite{sh05roms} \cite{madec17nemo}. In general, numerical prediction systems solve governing equations related to momentum conservation, mass conservation, heat exchange, salinity transport, and air--sea interaction, thereby providing physically consistent forecasts of ocean temperature fields. Compared with purely data-driven methods, numerical models have strong physical interpretability and can incorporate multiple environmental factors that directly affect SST variation, such as solar radiation, surface wind stress, latent and sensible heat fluxes, ocean currents, vertical mixing, and boundary conditions.

For example, the Global Forecast System (GFS) \cite{repelli2004statistical} integrates multiple physical factors, including the Navier--Stokes equations, solar radiation, and ocean latent heat exchange, to simulate sea temperature variations and provide SST predictions. By describing the coupled interactions between the atmosphere and ocean surface, GFS-based prediction systems can capture large-scale thermal changes and provide useful boundary or forcing information for regional ocean forecasting. In addition, the CMCC ocean prediction system \cite{storto2014cmcc,storto2016evaluation} combines various physical models and data assimilation techniques to jointly predict SST and other oceanic variables. By assimilating observational data into numerical simulations, CMCC improves the consistency between model states and real ocean conditions, which is essential for operational ocean forecasting.

Regional numerical models have also been extensively used for SST prediction in coastal and marginal sea regions. The Regional Ocean Modeling System (ROMS) \cite{shchepetkin2005regional} is a representative regional ocean model that solves primitive ocean equations under realistic terrain, boundary, and forcing conditions. It incorporates tidal forcing, wind fields, heat fluxes, boundary flow velocity, water level variation, river runoff, and baroclinic effects to simulate regional ocean circulation and predict SST evolution \cite{liu2020modeling,pullen2017coupled}. 

Despite their physical rigor and operational value, numerical models still face several limitations in SST prediction. First, they usually require extensive prior knowledge of ocean dynamics, accurate initial and boundary conditions, and carefully designed parameterization schemes. Second, the computational cost of high-resolution numerical simulations is very high, especially when long-term forecasts, ensemble prediction, or multi-variable coupled simulations are required. Third, numerical models may suffer from accumulated errors caused by uncertainties in atmospheric forcing, sparse observations, imperfect physical parameterizations, and unresolved sub-grid-scale processes. These limitations make it difficult for numerical models to achieve efficient and accurate SST prediction in highly dynamic regions.

\subsection{Data-Driven Models for SST Forecasting}

Data-driven models have become an important research direction for sea surface temperature (SST) forecasting. Unlike numerical models that explicitly solve complex thermodynamic and hydrodynamic equations, data-driven approaches learn the spatio-temporal evolution patterns of SST directly from historical observations or reanalysis products. Markov models \cite{xue2000enso}, vector autoregressive models \cite{laepple2007five}, autoregressive integrated moving average (ARIMA) models \cite{chen2022hybrid}, and support vector machines (SVMs) \cite{lins2010sea,lins2013prediction} have been employed for SST prediction. These models are generally limited in their ability to capture the complex spatiotemporal relationships in sea surface temperature and tend to perform poorly on large-scale datasets.

Recently, deep learning methods have significantly advanced data-driven SST forecasting \cite{zjl25tgrs, ljx26jstars, gf26mamba}. Existing deep learning-based approaches can generally be categorized into three groups:

\textit{1) Temporal Deep Learning Models: } Since SST observations naturally form temporal sequences, sequential models have been widely adopted to capture temporal dependencies in SST forecasting, and their effectiveness has been demonstrated in numerous studies \cite{cao2018brits,lai2018modeling,rangapuram2018deep}. Most early temporal forecasting methods are built upon recurrent neural networks (RNNs). For example, Raj et al. \cite{raj2022ardho} proposed the ArDHO model for SST prediction. Zhang et al. \cite{zhang2017prediction} first introduced Long Short-Term Memory (LSTM) networks into SST forecasting, after which LSTM-based models became widely used in this field \cite{guo2022prediction}. More recently, state space models, especially Mamba-based architectures, have also been explored for SST prediction. Jiang et al. proposed STDMamba \cite{jiang2025stdmamba}, a deep learning model for long-term fine-grained SST forecasting, which achieved promising performance on the NPO-SST and INO-SST datasets. However, existing Mamba-based SST forecasting methods mainly focus on temporal decomposition or sequential dependency modeling, while adaptive modeling of region-specific spatial dependencies remains insufficiently investigated.

\textit{2) Spatial Deep Learning Models: }
SST fields exhibit strong spatial heterogeneity due to the influence of ocean currents, monsoons, regional circulation patterns, coastal geometry, and other geographical and physical factors. Therefore, many studies treat SST distributions as gridded images and employ convolutional neural networks (CNNs) to extract local spatial features \cite{ham2019deep,zheng2020purely}. Since the quality and spatial resolution of gridded SST fields directly affect the spatial features that can be extracted, image quality enhancement and super-resolution techniques developed for remote sensing imagery are also relevant to SST field modeling \cite{xu2026diffusion, liu2024geometry}. Another representative line of research models SST fields as graphs, where different spatial locations are represented as nodes and graph convolutional networks (GCNs) are used to characterize spatial correlations. For instance, Zhang et al. \cite{zhang2021sea} developed a memory GCN that constructs a distance-based adjacency matrix to describe spatial dependencies among SST time series at different locations. These spatial models can achieve favorable performance, especially in short-term prediction tasks. Nevertheless, many existing graph-based SST forecasting methods rely on predefined distance-based graphs, static adjacency matrices, or fixed graph embeddings, which may fail to adequately capture region-specific, dynamic, and data-dependent ocean interactions.

\textit{3) Spatiotemporal Deep Learning Models: }
Spatiotemporal deep learning models integrate temporal and spatial modeling into a unified framework and have become one of the most mainstream directions for SST forecasting. A representative example is the Convolutional LSTM Network proposed by Shi et al. \cite{xingjian2015convolutional}, which combines CNNs for spatial feature extraction and LSTMs for temporal dependency modeling, making it well suited for SST prediction tasks \cite{xiao2019spatiotemporal}. Xie et al. \cite{xie2021evolving} further combined GRU with CNN to jointly learn spatiotemporal representations of SST fields. To improve spatial dependency modeling, EAGCN \cite{peng2023enhanced} replaces CNN-based spatial extraction with GCN-based graph modeling. In addition, Yang et al. proposed HiGRN \cite{yang2023higrn}, which introduces adaptive graph embeddings into spatiotemporal forecasting models, enabling the model to learn and adjust the graph structure of the target sea area to some extent. Building upon this idea, Zhao et al. \cite{zhao2024adaptive} further refined the adaptive graph learning architecture and proposed ASTGRN, achieving more accurate SST prediction results. Although these spatiotemporal models have greatly improved SST forecasting performance by jointly modeling temporal evolution and spatial interactions, many of them still depend on recurrent temporal units, predefined spatial graphs, or partially adaptive graph structures. Such designs may limit their ability to simultaneously capture long-range temporal dynamics and fully adaptive region-specific spatial dependencies.

To better position AOG-Net against prior arts, we highlight the key differences as follows. Compared with graph-based SST models such as MGCN \cite{zhang2021sea}, EAGCN \cite{peng2023enhanced}, and ASTGRN \cite{zhao2024adaptive}, which either use fixed distance-based adjacency matrices or learn partially adaptive embeddings, AOG-Net introduces a two-stage graph learning pipeline: an initial Gaussian-kernel similarity graph that preserves physical priors, followed by a graph spiking attention module that adaptively refines edge weights according to task-specific spatial dependencies. This design avoids the limitations of static graphs while maintaining interpretability. Compared with Mamba-based SST methods like STDMamba \cite{jiang2025stdmamba}, which focuses on temporal decomposition and unidirectional sequence modeling, AOG-Net employs a bidirectional Mamba architecture that scans historical sequences from both directions, thereby capturing more comprehensive temporal contexts for long-horizon prediction. Moreover, unlike STDMamba that does not explicitly model spatial interactions, AOG-Net integrates spatial graph learning and temporal Mamba as separate yet complementary modules, allowing each to focus on its respective source of dependency. These distinctions collectively constitute the main novelty of our approach.

In summary, existing SST forecasting methods either focus on temporal sequence modeling without explicit adaptive spatial structure learning, or employ graph-based spatial modeling with limited long-range temporal modeling capacity. AOG-Net is designed to bridge this gap by combining adaptive ocean graph learning with bidirectional Mamba in a unified spatiotemporal forecasting framework.

\begin{figure*}[ht]
  \centering
  \includegraphics[width=6in]{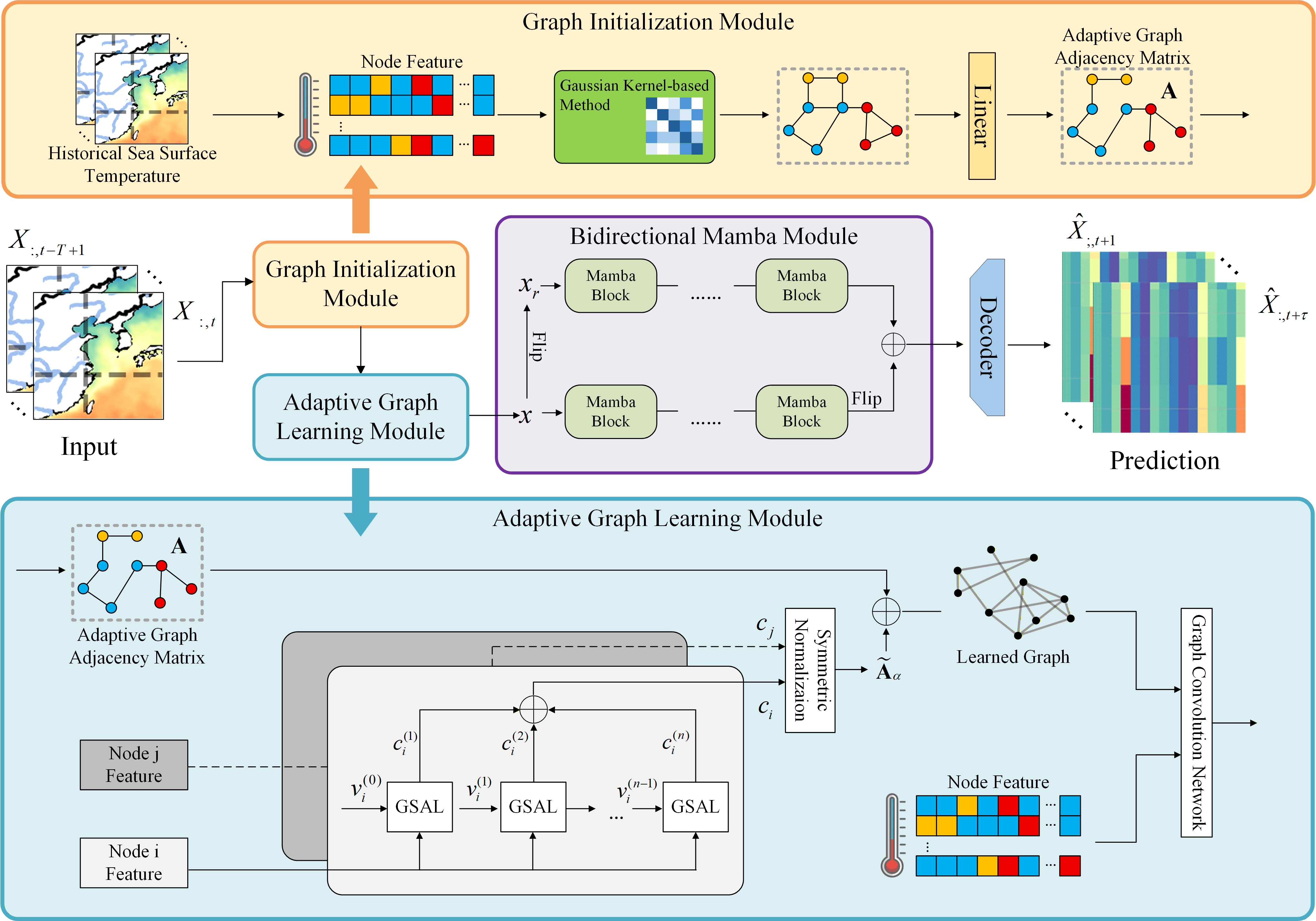}
  \caption{\textbf{Overall architecture of AOG-Net.} Historical SST sequences are first used to learn an initial similarity graph, which is adaptively refined by the graph spiking attention module. The refined graph is then processed by weighted graph convolution to extract spatial representations, and bidirectional Mamba models temporal dependencies within the historical window before the decoder outputs future SST fields.}
  \label{fig:Model}
\end{figure*}

\section{Preliminaries}

In gridded SST datasets, a sea surface region is discretized into a regular latitude-longitude grid. Throughout this paper, \textit{grid} refers to the whole spatial lattice, \textit{grid cell} refers to one spatial unit in the lattice, and \textit{node} refers to the graph representation of a valid ocean grid cell. Let ${R}$ denote a rectangular sea surface region divided into an $m\times n$ grid, where $m$ and $n$ are the numbers of grid cells along the latitude and longitude dimensions, respectively. Land cells are excluded, and the remaining $N$ valid ocean grid cells are used for forecasting.

At each time step $t$, the SST values of all valid ocean grid cells are represented by a vector $\mathbf{X}_t\in\mathbb{R}^{N}$. Given the historical SST sequence over the past $T$ time steps,
\begin{equation}
    \mathbf{X}_{:,t-T+1:t}=[\mathbf{X}_{t-T+1},\mathbf{X}_{t-T+2},\ldots,\mathbf{X}_t]\in\mathbb{R}^{N\times T},
\end{equation}
the forecasting objective is to predict SST values for all valid ocean grid cells over the next $\tau$ time steps:
\begin{equation}
    \hat{\mathbf{X}}_{:,t+1:t+\tau}=\text{F}_{\mathbf{\omega}}(\mathbf{X}_{:,t-T+1:t}),
\end{equation}
where $\text{F}_{\mathbf{\omega}}$ denotes the forecasting model and $\mathbf{\omega}$ denotes its learnable parameters.

To model spatial dependencies among ocean locations, we further learn a graph $\mathbf{G}=(\mathbf{V},\mathbf{E},\mathbf{A})$. Each node $v_i\in\mathbf{V}$ corresponds to one valid ocean grid cell, $\mathbf{E}$ denotes the edge set, and $\mathbf{A}\in\mathbb{R}^{N\times N}$ is the adjacency matrix storing edge weights between nodes. With this graph structure, the graph-based SST forecasting problem is formulated as
\begin{equation}
    \hat{\mathbf{X}}_{:,t+1:t+\tau}=\text{F}_{\mathbf{\omega}}(\mathbf{X}_{:,t-T+1:t};\mathbf{G}).
\end{equation}

\section{Methodology}

Fig.~\ref{fig:Model} shows the overall architecture of AOG-Net. Given historical SST observations, AOG-Net first builds an initial graph over valid ocean grid cells, then refines the graph with adaptive graph learning, extracts spatial representations with weighted graph convolution, and finally models temporal dependencies with bidirectional Mamba before decoding future SST fields. This design separates the two sources of dependency in SST data: the graph learning components focus on spatial interactions among ocean locations, while the bidirectional Mamba component focuses on long-term temporal evolution within the historical window. The three main components are described below.

\subsection{Graph Initialization Module}
For a sea area with $N$ valid ocean grid cells, we denote the historical SST input by $\mathbf{X}_{:,t-T+1:t}\in\mathbb{R}^{N\times T}$, where $T$ is the input window length. Each valid ocean grid cell is treated as a graph node $v_i$, and its node feature is the historical temperature sequence $\mathbf{h}_i\in\mathbb{R}^{1\times T}$. The initial graph is learned by measuring the similarity between every pair of node sequences:
\begin{equation}
    a_{xy}=\text{Similarity}(\mathbf{h}_x, \mathbf{h}_y),
\end{equation}
where $a_{xy}$ denotes the edge weight between nodes $v_x$ and $v_y$. Specifically, we use a Gaussian kernel to convert sequence distance into a nonnegative similarity score:
\begin{equation}
    a_{xy}=\exp\left(-\frac{\|\mathbf{h}_x-\mathbf{h}_y\|_2^2}{\epsilon^2}\right),
\end{equation}
where $\epsilon$ is Gaussian coefficient. A larger value of $a_{xy}$ indicates that two ocean grid cells exhibit more similar historical SST variation.  To reduce noisy weak connections and keep the graph sparse, edges with similarity lower than a threshold $\eta$ are removed:
\begin{equation}
    \bar{a}_{xy}=\begin{cases}
        a_{xy}, & a_{xy}\geq\eta,\\
        0, & a_{xy}<\eta.
    \end{cases}
\end{equation}
By computing all pairwise similarities after thresholding, we obtain the sparse initial adjacency matrix $\bar{\mathbf{A}}\in\mathbb{R}^{N\times N}$. To make the graph trainable rather than fully fixed, a learnable projection is applied to reweight the initial adjacency matrix:
\begin{equation}
    \mathbf{A}^{(0)}=\mathbf{W}_{A}\bar{\mathbf{A}},
\end{equation}
where $\mathbf{W}_{A}$ is a learnable parameter. This step does not discard the SST-similarity prior; instead, it allows the model to adjust the strength of retained edges during training. The resulting matrix $\mathbf{A}^{(0)}$ provides the initial spatial structure for the subsequent adaptive graph learning module.

\subsection{Adaptive Graph Learning Module}
\begin{figure}
  \centering
  \includegraphics[width=0.7\linewidth]{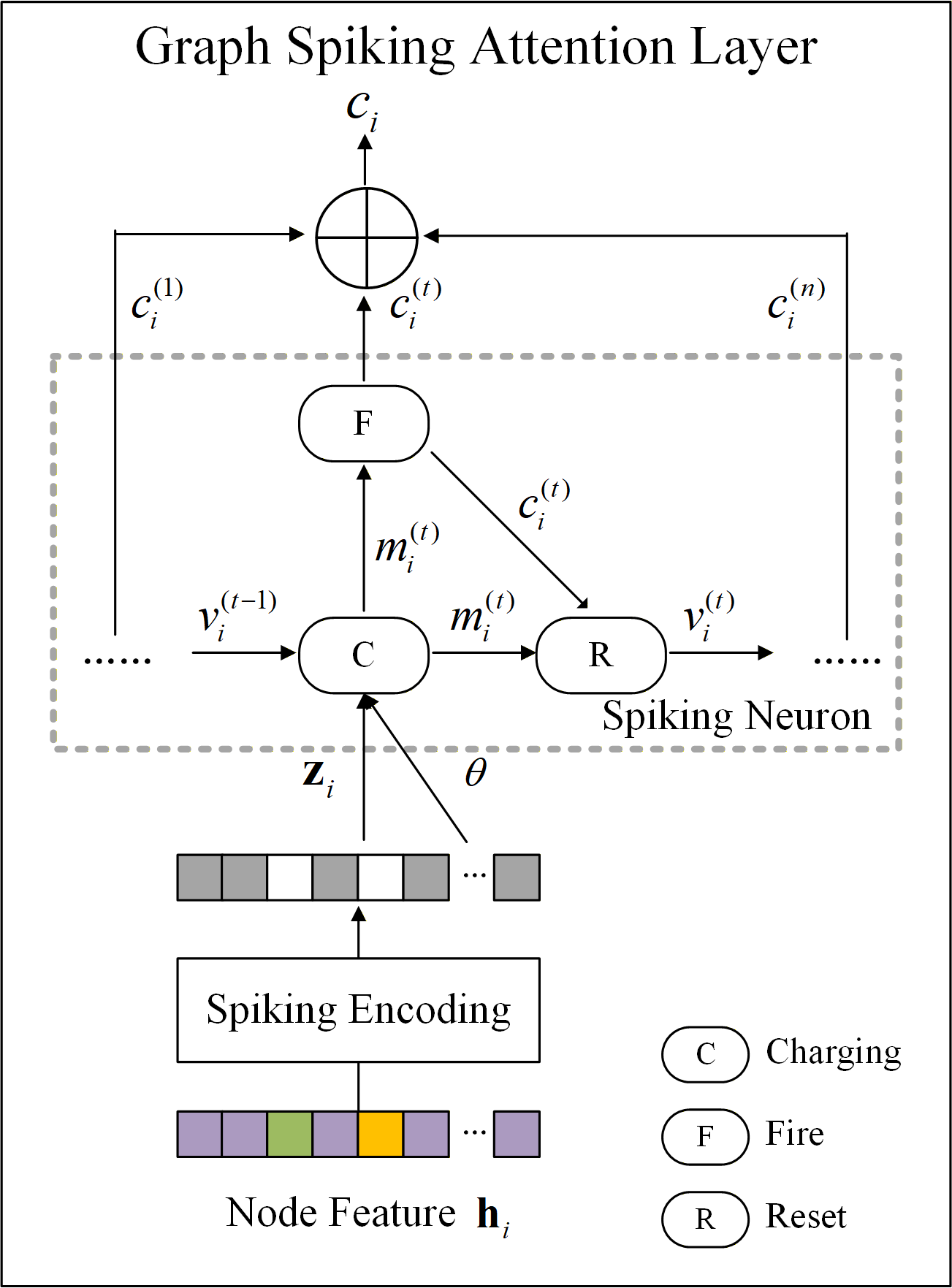}
  \caption{\textbf{Architecture of the Graph Spiking Attention Layer (GSAL).} Continuous SST node features are first converted into binary spike sequences by spiking encoding. The spike sequences of node are then processed by spiking neurons to compute attention responses, which will be normalized to obtain graph spiking attention coefficients for adaptive edge-weight refinement.}
  \label{fig:GSAL}
\end{figure}

The initial graph captures similarity in historical SST sequences, but it may not fully reflect region-specific ocean dependencies caused by currents, coastal geometry, and seasonal circulation. Therefore, the Adaptive Graph Learning (AGL) module further refines the graph structure by estimating attention coefficients between connected nodes. Instead of treating all retained edges equally, AGL learns which neighboring ocean grid cells should exchange more information for the current prediction task. For each input sample, the Gaussian similarity graph is recomputed from its 30-day historical SST window. The GSAL then produces sample-dependent edge coefficients during every forward pass, while its learnable parameters are updated once per mini-batch during training. This module consists of Graph Spiking Attention Layers (GSALs) and a weighted Graph Convolutional Network (GCN). Fig.~\ref{fig:GSAL} illustrates the architecture of GSAL. GSAL consists of two components: Spiking Encoding(SE) and Spiking Neuron(SN).

\textbf{Spiking Encoding.} For each node $v_i$, GSAL first converts the continuous historical sequence $\mathbf{h}_i$ into a binary spike sequence $\mathbf{z}_i$. For the $k$-th position in the input window, the encoding is defined as
\begin{equation}
    z_{ik}^{(p)}=\begin{cases}
        1, & \mathbf{h}_{ik}^{(p)}-\mathbf{h}_{i(k-1)}^{(p)}\geq\lambda,\\
        0, & \mathbf{h}_{ik}^{(p)}-\mathbf{h}_{i(k-1)}^{(p)}<\lambda\ \text{or}\ k=0,
    \end{cases}
\end{equation}
where {$z_{ik}^{(p)}$ and $\mathbf{h}_{ik}^{(p)}$ represent the $k$-th element of the sequence vector $\mathbf{z}_i$ and the feature vector $\mathbf{h}_i$, respectively. $p$ represents the current time step of GSAL. Similarly, we can obtain sequence $\mathbf{z}_j$ for input $\mathbf{h}_j$. By performing a shifted subtraction of $\mathbf{h}$ with itself and comparing the result with the threshold $\lambda$, we transform the feature vectors of all nodes in graph $G$ into discrete sequences $\mathbf{z}$.

\textbf{Spiking Neuron.} For a node pair $(v_i,v_j)$, the spike sequences $\mathbf{z}_i$ and $\mathbf{z}_j$ are processed by spiking neurons. 

\textit{Charging:} At step $t$, the membrane potentials are charged as
\begin{equation}
    \begin{aligned}
    m^{(t)}_{i}&=v^{(p-1)}_{i}+\mathbf{z}^{(p)}_i\mathbf{\theta}^{\top}_{1},\\
    m^{(t)}_{j}&=v^{(p-1)}_{j}+\mathbf{z}^{(p)}_j\mathbf{\theta}^{\top}_{2},
    \end{aligned}
\end{equation}
where $m^{(t)}$ is the membrane potential after neuronal
charging, $v^{(t-1)}$ is the membrane potential for the $t$-th Spiking Neuron block. $v^{(0)}=0$; $\mathbf{\theta}_{1}$ and $\mathbf{\theta}_{2}$ are trainable parameters. 

\textit{Firing:} The firing operation is
\begin{equation}
    c_i^{(p)}=\begin{cases}
        1, & m_i^{(p)}\geq \mu,\\
        0, & \text{otherwise},
    \end{cases}
\end{equation}
where $\mu$ is the firing threshold of the spiking neuron, and $c_j^{(p)}$ is computed in the same way.

\textit{Reset:} After firing, the membrane potential is reset by
\begin{equation}
    v_i^{(p)}=m_i^{(p)}-\mu c_i^{(p)},
\end{equation}
where $v^{(p)}$ is used for the next spiking neuron block.

The outputs over the input window are averaged to obtain node-level attention responses:
\begin{equation}
    \begin{aligned}
        c_i=\frac{1}{T}\sum_{p=1}^{\text{P}}c_i^{(p)},\\
        c_j=\frac{1}{T}\sum_{p=1}^{\text{P}}c_j^{(p)}.
    \end{aligned}
\end{equation}
where $\text{P}$ is the total time steps of GSAL.
The pairwise attention score is then computed as
\begin{equation}
    c_{ij}=c_i+c_j.
\end{equation}
Finally, the graph spiking attention coefficient is obtained by symmetric normalization:
\begin{equation}
    \alpha_{ij}=\frac{c_{ij}}{\sqrt{\sum_{j\in\mathcal{N}_i}c_{ij}}\sqrt{\sum_{i\in\mathcal{N}_j}c_{ij}}},
\end{equation}
where $\mathcal{N}_i$ denotes the neighbor set of node $v_i$. The refined adjacency matrix is learned by combining the initial edge weights with the learned attention coefficients:
\begin{equation}
    \tilde{\mathbf{A}}_{ij}=\alpha_{ij}\mathbf{A}^{(0)}_{ij}.
\end{equation}

Thus, $\tilde{\mathbf{A}}$ preserves the initial SST similarity structure while adaptively adjusting edge strengths according to learned spatial dependencies. Given the refined adjacency matrix, a weighted Graph Convolutional Network (GCN) extracts spatial representations from the node feature matrix $\mathbf{H}=[\mathbf{h}_1;\mathbf{h}_2;\cdots;\mathbf{h}_N]$:
\begin{equation}
    \mathbf{S}=\sigma\left(\tilde{\mathbf{D}}^{-\frac{1}{2}}\tilde{\mathbf{A}}\tilde{\mathbf{D}}^{-\frac{1}{2}}\mathbf{H}\mathbf{\Theta}\right),
\end{equation}
where $\tilde{\mathbf{D}}$ is the degree matrix of $\tilde{\mathbf{A}}$, $\Theta$ is a learnable weight matrix, and $\mathbf{S}$ denotes the spatial representation used by the temporal module.

\subsection{Bidirectional Mamba Module}
After graph-based spatial encoding, AOG-Net uses bidirectional Mamba to model temporal dependencies in the spatial representations. Mamba is based on a selective State Space Model (SSM), which captures long-range dependencies with linear complexity. Fig.~\ref{fig:Mamba} illustrates the architecture of a Mamba block.
\begin{figure}
  \centering
  \includegraphics[width=\linewidth]{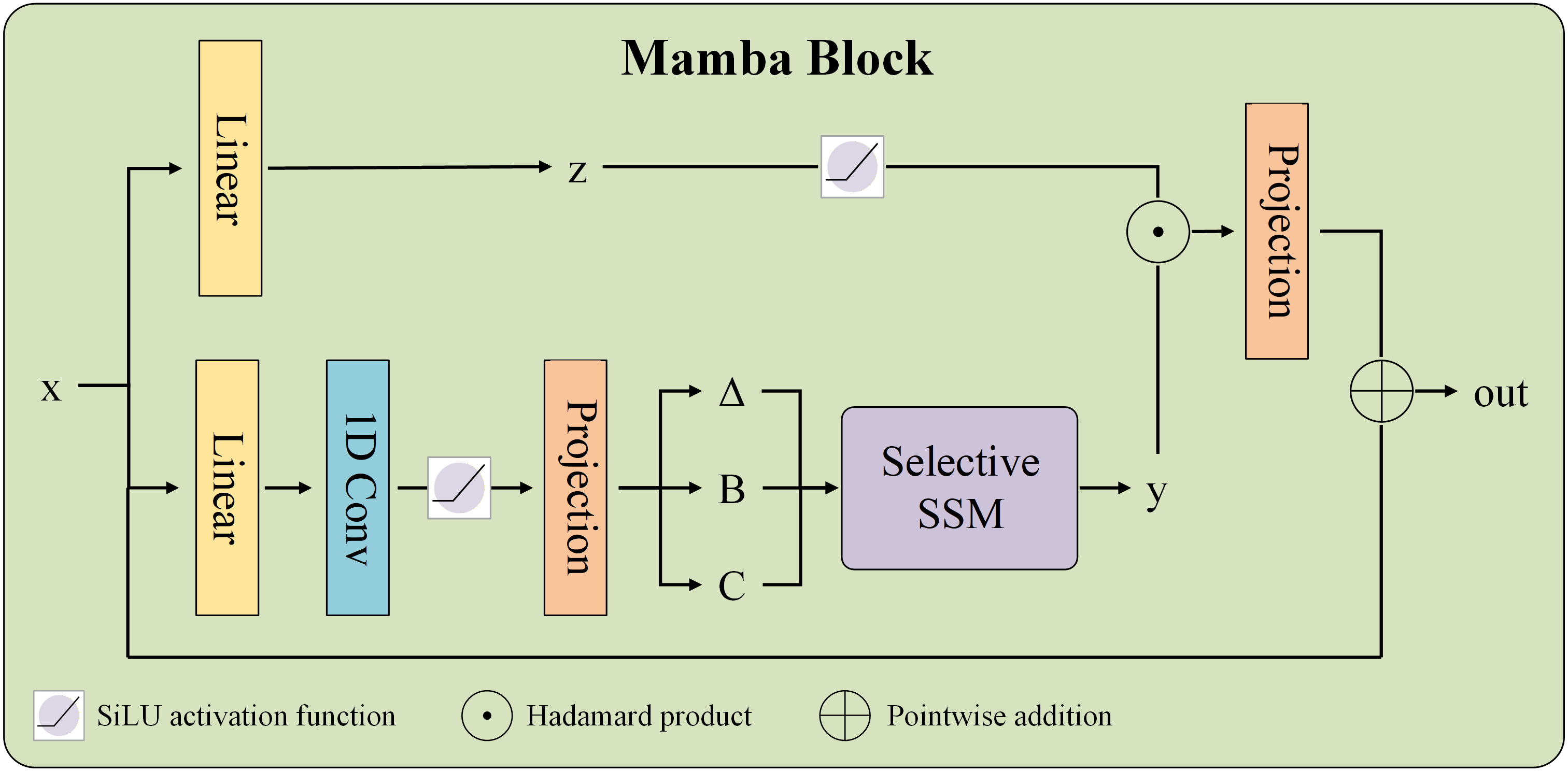}
  \caption{Details of the Mamba Block.}
  \label{fig:Mamba}
\end{figure}

For simplicity, let $x$ denote the temporal input to a Mamba block. The input is projected into a gating branch and a sequence-mixing branch. The sequence-mixing branch applies one-dimensional convolution and then generates the selective SSM parameters $\Delta$, $B$, and $C$:

\begin{equation}
\begin{aligned}
    &\mathbf{z}=\text{Linear}_{z}(\mathbf{x}),\\
    &\mathbf{x}'=\text{Conv1D}(\text{Linear}_{in}(\mathbf{x})),\\
    &(\mathbf{\Delta},\mathbf{B},\mathbf{C})=\text{Projections}(\text{SiLU}(\mathbf{x}')),\\
    &\mathbf{y}=\text{SSM}_{\text{SelectiveScan}}(\mathbf{\Delta},\mathbf{B},\mathbf{C})(\mathbf{x}'),\\
    &\text{Mamba}(\mathbf{x})=\text{Linear}_{out}(\text{SiLU}(\mathbf{z})\odot \mathbf{y})+\mathbf{x},
\end{aligned}
\end{equation}

where $z$ is gating signal, $\Delta$ is step size parameter, $B$ is input projection matrix, $C$ is output projection matrix, $y$ is SSM output sequence, $\text{Mamba}(\cdot)$ represents Mamba block, and $\odot$ denotes element-wise multiplication.

To exploit temporal information from both directions within the observed historical window, AOG-Net applies two independent Mamba blocks. The first block scans the sequence in chronological order, while the second scans the same historical sequence in reverse order. The reverse output is flipped back before fusion:
\begin{equation}
\begin{aligned}
    &\mathbf{x}_r=\text{Flip}(\textbf{x}),\\
    &\mathbf{y}_f=\text{Mamba}_{f}(\mathbf{x}),\\
    &\mathbf{y}_r=\text{Flip}(\text{Mamba}_{r}(\mathbf{x}_r)),\\
    &\mathbf{H}_{t}=\text{Linear}_{b}(\mathbf{y}_f+\mathbf{y}_r),\\
    &\hat{\mathbf{X}}_{:,t+1:t+\tau}=\text{Decoder}(\mathbf{H}_{t}).
\end{aligned}
\end{equation}
where $\text{Flip}(\cdot)$ represents reverse operation, $x_r$ is reversed input sequence, $\text{Mamba}_f$ represents forward Mamba block and $\text{Mamba}_r$ is reverse Mamba block. $y_f$ and $y_r$ are forward and reverse output, respectively. $\mathbf{H}_t$ is fused temporal representation. Only historical observations are used in both directions; the reverse branch scans the input window backward and does not access future target values. The decoder is a single linear layer, it will map the fused temporal representation to SST predictions for all valid ocean grid cells over the next $\tau$ time steps. Finally, we choose mean squared error as the loss function for training.

\section{Experimental Results and Analysis}
We evaluate AOG-Net on SST forecasting tasks over three representative marine regions of China: the Bohai Sea, the East China Sea (ECS), and the South China Sea (SCS). The experiments are designed to assess prediction accuracy across multiple forecasting horizons and to compare AOG-Net with representative temporal, spatial, and spatiotemporal baselines.

\begin{table}[h!] 
\footnotesize
\centering
  \caption{Summary of the NOAA OI-SST datasets used in the three study regions.}
  \label{tab:dataset}
  \setlength{\tabcolsep}{3pt} 
  \begin{tabular}{l|ccc}
    \toprule
    \textbf{Dataset} & \textbf{Bohai Sea} & \textbf{East China Sea} & \textbf{South China Sea}\\
    \midrule
    Time & \multicolumn{3}{c}{1982/01/01 - 2022/10/10}\\
    Latitude & $37^{\circ}$N-$41^{\circ}$N & $28^{\circ}$N-$32^{\circ}$N & $7.5^{\circ}$N-$15.5^{\circ}$N\\
    Longitude & $117.5^{\circ}$E-$122^{\circ}$E & $123.25^{\circ}$E-$129.25^{\circ}$E & $112.5^{\circ}$E-$117.5^{\circ}$E\\
    grid cells & 162 & 384 & 640\\
  \bottomrule
\end{tabular}
\end{table}
\subsection{Datasets}
We used the Optimum Interpolation SST (OI-SST) dataset provided by the National Oceanic and Atmospheric Administration (NOAA) for our SST prediction task. The dataset is publicly available\footnote{https://www.ncei.noaa.gov/data/sea-surface-temperature-optimum-interpolation}. To ensure comparability with the baselines, we sampled 14,893 data points over the same time period and across the same sea areas, which is consistent with the baselines~\cite{zhao2024adaptive}. For each sea area, the data were gridded at a spatial resolution of $0.25^{\circ}\times 0.25^{\circ}$. The dataset was split chronologically into training, validation, and test sets with proportions of 70\%, 20\%, and 10\%, respectively, ensuring that all samples in the validation and test sets are from later time periods than those in the training set, with no temporal leakage. The min-max method is adopted for data normalization. Detailed information about the dataset is summarized in Table ~\ref{tab:dataset}.

\subsection{Baselines}
We compare our AOG-Net with 13 state-of-the-art methods for SST forecasting, including 2 traditional time-series prediction methods and 11 deep learning-based prediction methods.

\textit{Traditional Time-Series Prediction Methods:}
\begin{itemize}
    \item \textit{Historical Average (HA):} This approach treats the SST data as a seasonal process and generates predictions by computing a weighted average of prior seasonal observations.
    \item \textit{Support Vector Regression (SVR):} It uses a linear SVM for prediction task.
\end{itemize}

\textit{Deep Learning-Based Prediction Methods:}
\begin{itemize}
    \item \textit{LSTM, GRU, and LSTM-Adaboost} \cite{xiao2019short}: These three models have both long- and short-term memory capabilities to model sequence data.
    \item \textit{GRU Encoder–Decoder (GED)} \cite{xie2019adaptive}: This model uses GRU and GCN to predict future SST.
    \item \textit{Multigraph Convolution Network (MGCN)} \cite{zhang2021sea}: It integrates graph convolution with 1-D convolution to simultaneously address spatial and temporal correlations.
    \item \textit{Convolutional Gated Multilayer Perceptron (CGMP)} \cite{xie2021evolving}: It uses CNN and GRU to mine spatial and temporal information, and an MLP layer fuses multidimensional spatiotemporal information.
    \item \textit{EAGCN} \cite{peng2023enhanced}: This model combines static and dynamic graph with temporal embedding to capture long-term SST spatiotemporal dependencies.
    \item \textit{Multilayer CSACL Network} \cite{zhang2023csacl}: It uses a multi-layer ConvLSTM with a channel-spatial attention module to capture spatiotemporal features for short-term SST prediction.
    \item \textit{Hierarchical Graph Recurrent Network (HiGRN)} \cite{yang2023higrn}: This model learns SST patterns and region-level correlations via hierarchical graph convolution, then fuses them with multi-level attention and a recurrent network for SST prediction.
    \item \textit{Adaptive Spatiotemporal Graph Recurrent Network (ASTGRN)} \cite{zhao2024adaptive}: It is a model based on adaptive node embedding learning and GRU.
    \item \textit{Spatiotemporal Decomposition Mamba (STDMamba)} \cite{jiang2025stdmamba}: It decomposes sequences into trend and fluctuation components via Gaussian-weighted decomposition, and models them using Mamba to predict future SST.
\end{itemize}

\subsection{Evaluation Metrics}
We used MAE, RMSE, and MAPE to measure the experimental results. Their calculation formulas are as follows:
\begin{equation}
\begin{aligned}
    &\text{MAE}=\frac{1}{n}\sum^{n}_{i=1}|y_i-\hat{y}_i|\\
    &\text{RMSE}=\sqrt{\frac{1}{n}\sum^n_{i=1}(y_i-\hat{y}_i})^2\\
    &\text{MAPE}=\frac{1}{n}\sum^n_{i=1}|\frac{y_i-\hat{y}_i}{y_i}|\times100\%
\end{aligned}
\end{equation}
where $n$ is the number of samples to be predicted, $y$ and $\hat{y}$ are true and predicted values, respectively.

\begin{table*}[ht!]
\footnotesize
\centering
  \caption{Performance comparison of different methods on the Bohai Sea dataset. The \textbf{bold} and \underline{underline} denote the best and second results.}
  \label{tab:Bohai results}
  \begin{tabular}{c|ccc|ccc|ccc|ccc}
    \toprule
    \multirow{2}{*}{\textbf{Model}} & \multicolumn{3}{c|}{\textbf{Lead Time 3 Days}} & \multicolumn{3}{c|}{\textbf{Lead Time 7 Days}} & \multicolumn{3}{c|}{\textbf{Lead Time 12 Days}} & \multicolumn{3}{c}{\textbf{Lead Time 15 Days}}\\
    \cmidrule{2-13} 
     & \textbf{MAE} & \textbf{RMSE} & \textbf{MAPE} & \textbf{MAE} & \textbf{RMSE} & \textbf{MAPE} & \textbf{MAE} & \textbf{RMSE} & \textbf{MAPE} & \textbf{MAE} & \textbf{RMSE} & \textbf{MAPE}\\
    \midrule
    HA & 1.102 & 1.348 & 23.64\% & 1.354 & 1.648 & 28.78\% & 1.669 & 2.023 & 35.46\% & 1.858 & 2.250 & 39.63\%\\
    SVR & 0.647 & 0.869 & 17.15\% & 0.850 & 1.130 & 23.37\% & 1.033 & 1.357 & 29.86\% & 1.132 & 1.477 & 33.69\%\\
    LSTM \cite{xiao2019short} & 0.703 & 0.918 & 21.19\% & 0.830 & 1.064 & 22.81\% & 0.931 & 1.206 & 24.70\% & 0.972 & 1.238 & 27.28\%\\
    GRU \cite{xiao2019short} & 0.584 & 0.755 & 14.89\% & 0.778 & 1.004 & 20.59\% & 0.874 & 1.125 & 24.04\% & 0.919 & 1.209 & 27.38\%\\
    LSTM-Adaboost \cite{xiao2019short} & 0.514 & 0.685 & 14.66\% & 0.713 & 0.926 & 18.40\% & 0.847 & 1.071 & 24.26\% & 0.902 & 1.196 & 27.18\%\\
    GED \cite{xie2019adaptive} & 0.538 & 0.713 & 13.76\% & 0.748 & 0.972 & 18.06\% & 0.864 & 1.113 & 23.48\% & 0.910 & 1.170 & 24.69\%\\
    MGCN \cite{zhang2021sea} & 0.593 & 0.783 & 15.52\% & 0.740 & 0.973 & 18.49\% & 0.915 & 1.191 & 21.93\% & 0.939 & 1.209 & 24.03\%\\
    CGMP \cite{xie2021evolving} & 0.550 & 0.727 & 14.28\% & 0.725 & 0.945 & 21.18\% & 0.859 & 1.103 & 26.26\% & 0.985 & 1.266 & 29.66\%\\
    EAGCN \cite{peng2023enhanced} & 0.690 & 0.901 & 12.82\% & 0.820 & 1.060 & 15.77\% & 0.890 & 1.140 & 19.64\% & 0.910 & 1.160 & 20.45\%\\
    CSACL \cite{zhang2023csacl} & 0.576 & 0.684 & 13.22\% & 0.732 & 0.916 & 16.79\% & 0.870 & 1.084 & 19.79\% & 0.941 & 1.166 & 21.07\%\\
    HiGRN \cite{yang2023higrn} & 0.516 & 0.674 & 14.30\% & 0.697 & 0.893 & 18.31\% & 0.822 & 1.047 & 21.49\% & 0.880 & 1.115 & 22.48\%\\
    ASTGRN \cite{zhao2024adaptive} & 0.503 & 0.658 & 12.65\% & 0.677 & 0.869 & \underline{15.56\%} & 0.798 & 1.013 & \underline{19.45\%} & 0.849 & 1.071 & \underline{20.34\%}\\
    STDMamba \cite{jiang2025stdmamba} & \underline{0.429} & \underline{0.582} & \underline{10.91\%} & \underline{0.559} & \underline{0.756} & 15.66\% & \underline{0.686} & \underline{0.919} & 19.81\% & \underline{0.767} & \underline{1.035} & 21.76\%\\
    \rowcolor{bg} AOG-Net (ours) & \textbf{0.421} & \textbf{0.558} & \textbf{10.82\%} & \textbf{0.488} & \textbf{0.643} & \textbf{13.61\%} & \textbf{0.500} & \textbf{0.649} & \textbf{13.91\%} & \textbf{0.530} & \textbf{0.658} & \textbf{14.02\%}\\
    \rowcolor{gy} Improvement (\%) & 1.86$\downarrow$ & 4.12$\downarrow$ & 0.82$\downarrow$ & 12.70$\downarrow$ & 14.95$\downarrow$ & 12.53$\downarrow$ & 27.11$\downarrow$ & 29.38$\downarrow$ & 28.48$\downarrow$ & 30.90$\downarrow$ & 36.43$\downarrow$ & 31.07$\downarrow$ \\
  \bottomrule
\end{tabular}
\end{table*}

\begin{table*}
\footnotesize
\centering
  \caption{Performance comparison of different methods on the ECS dataset. The \textbf{bold} and \underline{underline} denote the best and second results.}
  \label{tab:ECS results}
  \begin{tabular}{c|ccc|ccc|ccc|ccc}
    \toprule
    \multirow{2}{*}{\textbf{Model}} & \multicolumn{3}{c|}{\textbf{Lead Time 3 Days}} & \multicolumn{3}{c|}{\textbf{Lead Time 7 Days}} & \multicolumn{3}{c|}{\textbf{Lead Time 12 Days}} & \multicolumn{3}{c}{\textbf{Lead Time 15 Days}}\\
    \cmidrule{2-13} 
     & \textbf{MAE} & \textbf{RMSE} & \textbf{MAPE} & \textbf{MAE} & \textbf{RMSE} & \textbf{MAPE} & \textbf{MAE} & \textbf{RMSE} & \textbf{MAPE} & \textbf{MAE} & \textbf{RMSE} & \textbf{MAPE}\\
    \midrule
    HA & 0.707 & 0.908 & 3.38\% & 0.836 & 1.071 & 3.99\% & 0.990 & 1.265 & 4.73\% & 1.082 & 1.380 & 5.17\%\\
    SVR & 0.550 & 0.691 & 2.45\% & 0.724 & 0.938 & 3.34\% & 0.880 & 1.154 & 4.14\% & 0.962 & 1.262 & 4.50\%\\
    LSTM \cite{xiao2019short} & 0.531 & 0.699 & 2.53\% & 0.648 & 0.851 & 3.06\% & 0.713 & 0.950 & 3.30\% & 0.751 & 0.999 & 3.52\%\\
    GRU \cite{xiao2019short} & 0.474 & 0.622 & 2.24\% & 0.696 & 0.913 & 3.22\% & 0.802 & 1.058 & 3.69\% & 0.813 & 1.084 & 3.74\%\\
    LSTM-Adaboost \cite{xiao2019short} & 0.465 & 0.625 & 2.26\% & 0.593 & 0.781 & 2.92\% & 0.689 & 0.899 & 3.43\% & 0.731 & 0.954 & 3.60\%\\
    GED \cite{xie2019adaptive} & 0.479 & 0.632 & 2.31\% & 0.669 & 0.873 & 3.23\% & 0.735 & 0.951 & 3.52\% & 0.813 & 1.044 & 3.87\%\\
    MGCN \cite{zhang2021sea} & 0.464 & 0.618 & 2.27\% & 0.627 & 0.814 & 3.04\% & 0.708 & 0.914 & 3.44\% & 0.755 & 0.975 & 3.63\%\\
    CGMP \cite{xie2021evolving} & 0.468 & 0.607 & 2.29\% & 0.615 & 0.797 & 3.03\% & 0.730 & 0.935 & 3.61\% & 0.766 & 0.984 & 3.71\%\\
    EAGCN \cite{peng2023enhanced} & 0.459 & 0.601 & 2.21\% & 0.627 & 0.793 & 3.01\% & 0.694 & 0.911 & 3.47\% & 0.775 & 0.954 & 3.59\%\\
    CSACL \cite{zhang2023csacl} & 0.450 & 0.598 & 2.23\% & 0.619 & 0.799 & 2.95\% & 0.790 & 0.891 & 3.38\% & 0.844 & 0.932 & 3.48\%\\
    HiGRN \cite{yang2023higrn} & 0.444 & 0.597 & 2.10\% & 0.597 & 0.790 & 2.79\% & 0.686 & 0.904 & 3.17\% & 0.728 & 0.958 & 3.35\%\\
    ASTGRN \cite{zhao2024adaptive} & 0.424 & 0.574 & \underline{2.00\%} & 0.577 & 0.762 & 2.68\% & 0.664 & 0.871 & 3.06\% & 0.704 & 0.921 & 3.23\%\\
    STDMamba \cite{jiang2025stdmamba} & \underline{0.416} & \underline{0.546} & 2.05\% & \underline{0.476} & \underline{0.650} & \underline{2.30\%} & \underline{0.529} & \underline{0.734} & \underline{2.74\%} & \underline{0.609} & \underline{0.789} & \underline{2.81\%}\\
    \rowcolor{bg} AOG-Net (ours) & \textbf{0.390} & \textbf{0.541} & \textbf{2.00\%} & \textbf{0.458} & \textbf{0.603} & \textbf{2.18\%} & \textbf{0.468} & \textbf{0.695} & \textbf{2.64\%} & \textbf{0.491} & \textbf{0.600} & \textbf{2.26\%}\\
    \rowcolor{gy}Improvement (\%) & 6.25$\downarrow$ & 0.92$\downarrow$ & 0.02$\downarrow$ & 3.78$\downarrow$ & 7.23$\downarrow$ & 5.22$\downarrow$ & 11.53$\downarrow$ & 5.31$\downarrow$ & 3.65$\downarrow$ & 19.38$\downarrow$ & 23.95$\downarrow$ & 19.57$\downarrow$\\
  \bottomrule
\end{tabular}
\end{table*}

\subsection{Experimental Settings} 
The following are our experimental settings. We used the AdamW optimizer with an initial learning rate of 0.003, which gradually decreases as the model trains; the input historical window length $T$ is 30, the batch size is 128, and the number of epochs is 100. For the Graph Initialization Module, we set the edge retention threshold to 0.1, meaning that two nodes with a similarity below 0.1 are directly considered to have no edge between them and are assigned no weight. For the AGL Module, we set $\mu$ in GSAL to 0.3, the number of GSAL layers $n$ to 3, and the initial membrane potential $v^{(0)}$ to 0. For the Bidirectional Mamba Module, since a large number of Mamba blocks would drastically increase the time overhead of the model with virtually no change in performance, we set the number of Mamba blocks to 2. Additionally, the 1D convolution kernel size in the Mamba model was set to 4, the hidden state dimension was set to 16, and the expansion factor was set to 2.

We evaluate all the models on SST prediction task in Bohai Sea, ECS, and SCS over 3-, 7-, 12-, and 15-day forecasting horizons. To ensure comparability, we follow the experimental setting of ASTGRN \cite{zhao2024adaptive}. 
The baseline results except for STDMamba are taken from ASTGRN\cite{zhao2024adaptive}. For STDMamba \cite{jiang2025stdmamba}, we re-implemented and evaluated the model under identical experimental conditions as AOG-Net, including the same preprocessing, normalization, forecast window configuration, and evaluation protocols, to ensure a fully fair and rigorous comparison.
\begin{table*}
\footnotesize
\centering
  \caption{Performance comparison of different methods on the SCS dataset. The \textbf{bold} and \underline{underline} denote the best and second results.}
  \label{tab:SCS results}
  \begin{tabular}{c|ccc|ccc|ccc|ccc}
    \toprule
    \multirow{2}{*}{\textbf{Model}} & \multicolumn{3}{c|}{\textbf{Lead Time 3 Days}} & \multicolumn{3}{c|}{\textbf{Lead Time 7 Days}} & \multicolumn{3}{c|}{\textbf{Lead Time 12 Days}} & \multicolumn{3}{c}{\textbf{Lead Time 15 Days}}\\
    \cmidrule{2-13} 
     & \textbf{MAE} & \textbf{RMSE} & \textbf{MAPE} & \textbf{MAE} & \textbf{RMSE} & \textbf{MAPE} & \textbf{MAE} & \textbf{RMSE} & \textbf{MAPE} & \textbf{MAE} & \textbf{RMSE} & \textbf{MAPE}\\
    \midrule
    HA & 0.491 & 0.629 & 1.72\% & 0.529 & 0.677 & 1.85\% & 0.572 & 0.733 & 2.01\% & 0.597 & 0.765 & 2.09\%\\
    SVR & 0.328 & 0.437 & 1.15\% & 0.499 & 0.574 & 1.56\% & 0.590 & 0.701 & 1.94\% & 0.636 & 0.771 & 2.16\%\\
    LSTM \cite{xiao2019short}& 0.350 & 0.456 & 1.21\% & 0.443 & 0.578 & 1.55\% & 0.481 & 0.630 & 1.67\% & 0.508 & 0.664 & 1.77\%\\
    GRU \cite{xiao2019short} & 0.386 & 0.506 & 1.34\% & 0.436 & 0.565 & 1.52\% & 0.458 & 0.601 & 1.60\% & 0.500 & 0.649 & 1.74\%\\
    LSTM-Adaboost \cite{xiao2019short} & 0.315 & 0.435 & 1.11\% & 0.395 & 0.525 & 1.40\% & 0.440 & 0.576 & 1.56\% & 0.447 & 0.585 & 1.59\%\\
    GED \cite{xie2019adaptive} & 0.353 & 0.456 & 1.23\% & 0.443 & 0.564 & 1.54\% & 0.501 & 0.638 & 1.75\% & 0.530 & 0.675 & 1.85\%\\
    MGCN \cite{zhang2021sea} & 0.321 & 0.437 & 1.12\% & 0.403 & 0.518 & 1.48\% & 0.483 & 0.617 & 1.64\% & 0.521 & 0.665 & 1.71\%\\
    CGMP \cite{xie2021evolving} & 0.337 & 0.445 & 1.19\% & 0.389 & 0.508 & 1.38\% & 0.426 & 0.553 & 1.51\% & 0.465 & 0.603 & 1.65\%\\
    EAGCN \cite{peng2023enhanced} & 0.289 & 0.440 & 0.98\% & 0.372 & 0.500 & 1.29\% & 0.434 & 0.591 & 1.52\% & 0.490 & 0.634 & 1.67\%\\
    CSACL \cite{zhang2023csacl} & 0.278 & 0.370 & 0.97\% & 0.359 & 0.520 & 1.29\% & 0.430 & 0.592 & 1.49\% & 0.460 & 0.622 & 1.64\%\\
    HiGRN \cite{yang2023higrn} & 0.282 & 0.365 & 0.97\% & 0.388 & 0.501 & 1.34\% & 0.445 & 0.578 & 1.54\% & 0.491 & 0.633 & 1.70\%\\
    ASTGRN \cite{zhao2024adaptive} & \underline{0.268} & \underline{0.356} & \underline{0.93\%} & \underline{0.354} & \underline{0.464} & \underline{1.23\%} & \underline{0.407} & \underline{0.538} & \underline{1.42\%} & \underline{0.434} & \underline{0.574} & \underline{1.51\%}\\
    STDMamba \cite{jiang2025stdmamba} & 0.283 & 0.402 & 1.01\% & 0.386 & 0.517 & 1.38\% & 0.462 & 0.605 & 1.66\% & 0.463 & 0.630 & 1.74\%\\
    \rowcolor{bg}AOG-Net (ours) & \textbf{0.252} & \textbf{0.279} & \textbf{0.73\%} & \textbf{0.301} & \textbf{0.361} & \textbf{0.97\%} & \textbf{0.361} & \textbf{0.460} & \textbf{1.25\%} & \textbf{0.380} & \textbf{0.459} & \textbf{1.27\%}\\
    \rowcolor{gy}Improvement (\%) & 5.97$\downarrow$ & 21.63$\downarrow$ & 21.51$\downarrow$ & 14.97$\downarrow$ & 22.20$\downarrow$ & 21.14$\downarrow$ & 11.30$\downarrow$ & 14.50$\downarrow$ & 11.97$\downarrow$ & 12.44$\downarrow$ & 20.03$\downarrow$ & 15.89$\downarrow$\\
  \bottomrule
\end{tabular}
\end{table*}

\subsection{Experimental Results}
\textbf{Quantitative Comparison:} As shown in \Cref{tab:Bohai results,tab:ECS results,tab:SCS results}, AOG-Net outperforms all baselines across all datasets, prediction horizons, and evaluation metrics. The improvements are particularly evident in long-term forecasting. For the 15-day prediction task, AOG-Net reduces MAE by 30.90\%, 19.38\%, and 12.44\% on the Bohai Sea, ECS, and SCS datasets, respectively, compared with the best-performing baselines. These gains mainly come from two aspects. First, the graph initialization module and adaptive graph learning module enable AOG-Net to capture region-specific spatial dependencies among ocean grids and learn an informative graph representation of each sea area. Second, the Bidirectional Mamba module effectively models long-range temporal dependencies in historical SST sequences, which is especially beneficial for longer prediction horizons. Notably, AOG-Net achieves the largest improvement on the Bohai Sea dataset. This may be because the Bohai Sea has a smaller spatial extent and a relatively simpler spatial structure than ECS and SCS, allowing the adaptive graph learning module to capture its spatial dependencies more accurately.

\textbf{Qualitative Comparison:} \Cref{fig:Visualization_bohai,fig:Visualization_ECS,fig:Visualization_SCS} shows that the predicted SST field is visually consistent with the ground truth, indicating that AOG-Net can effectively capture the spatial distribution of SST. Quantitatively, AOG-Net also achieves substantial improvements in RMSE and MAPE, outperforming the best-performing baseline by 36.43\% and 31.07\%, respectively, on the 15-day prediction task for Bohai Sea. These results suggest that AOG-Net can reduce large local prediction errors and produce more stable forecasts. In particular, by jointly learning adaptive spatial dependencies and long-range temporal patterns, AOG-Net can better model challenging regions with sharp or extreme temperature variations. The visualization further supports this observation: most predicted grid values are close to the ground truth, while only a few locations exhibit noticeable discrepancies. Furthermore, on ECS and SCS, the locations with larger discrepancies tend to be more concentrated in winter and be more smoothly in summer. Since the temperature differences in ECS and SCS are larger in winter, this may affect the model's ability to extract information, potentially leading to concentrated regions of larger errors in the prediction results during that season. In contrast, Bohai exhibits small temperature differences in winter and large temperature differences in summer, so its winter prediction results are smoother than its summer ones, which is consistent with our speculation.

To examine whether the learned graph captures physically meaningful spatial relationships, we visualize the adaptive graph learned by AOG-Net together with the corresponding SST fields. Specifically, for each study region, representative samples from different seasons are selected, and the learned graph edges are superimposed on the SST maps. As shown in Fig.~\ref{fig:P}, the edges are not distributed uniformly across the domain; instead, they tend to connect locations with similar or smoothly varying SST patterns. This correspondence indicates that AOG-Net learns spatial dependencies that are consistent with the observed thermal structure of each sea area, rather than relying solely on geometric proximity.

\begin{figure}
  \centering
  \includegraphics[width=0.7\linewidth]{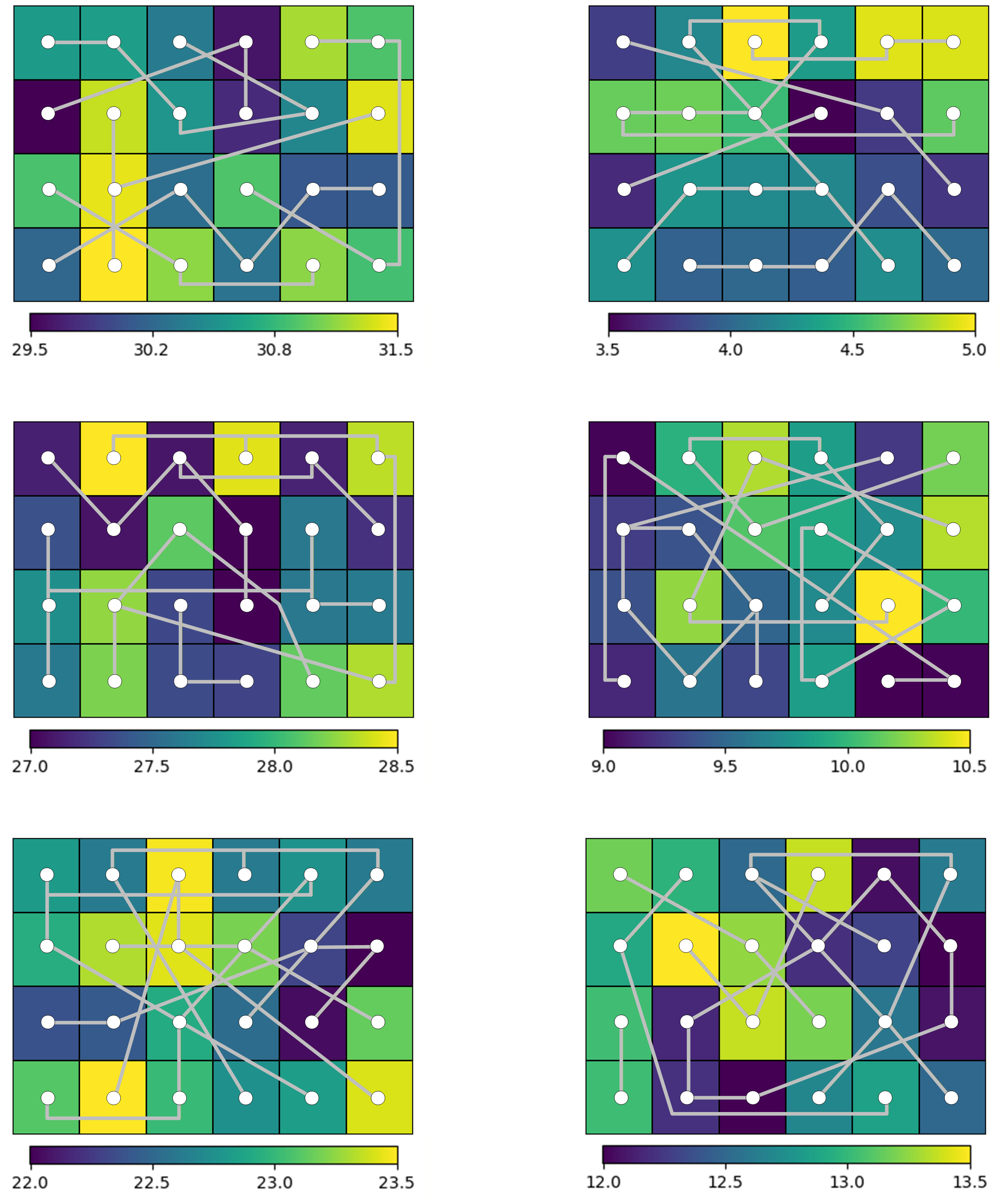}
  \caption{Spatial visualization of the adaptive graph learned by AOG-Net superimposed on the SST field, showing that the learned edges capture physically meaningful temperature dependencies among different subregions.}
  \label{fig:P}
\end{figure}

\begin{figure*}[t!] 
\centering
\begin{minipage}{0.29\textwidth}
\centering
\includegraphics[width=\textwidth]{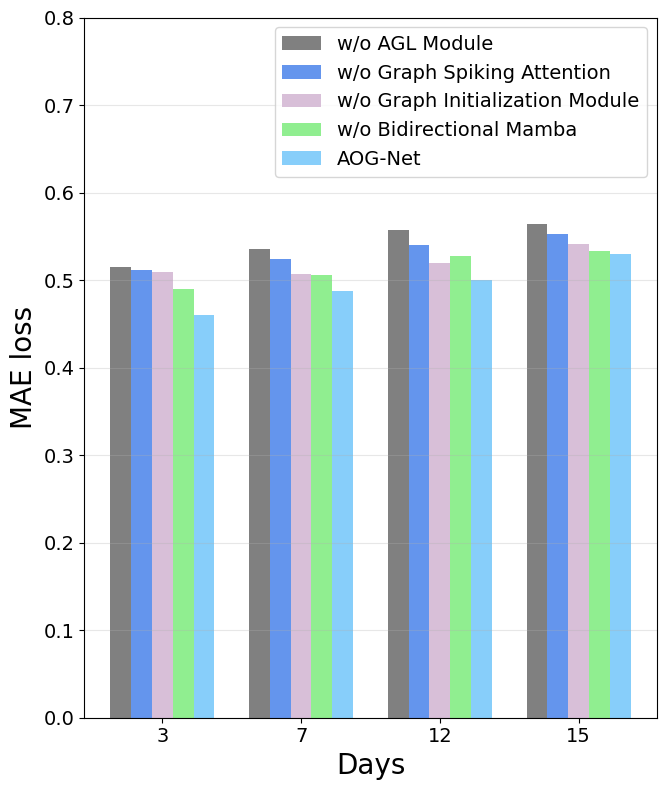}
\vspace{4pt} 
\text{\small(a) Bohai Sea}
\end{minipage}
\hfill
\begin{minipage}{0.29\textwidth}
\centering
\includegraphics[width=\textwidth]{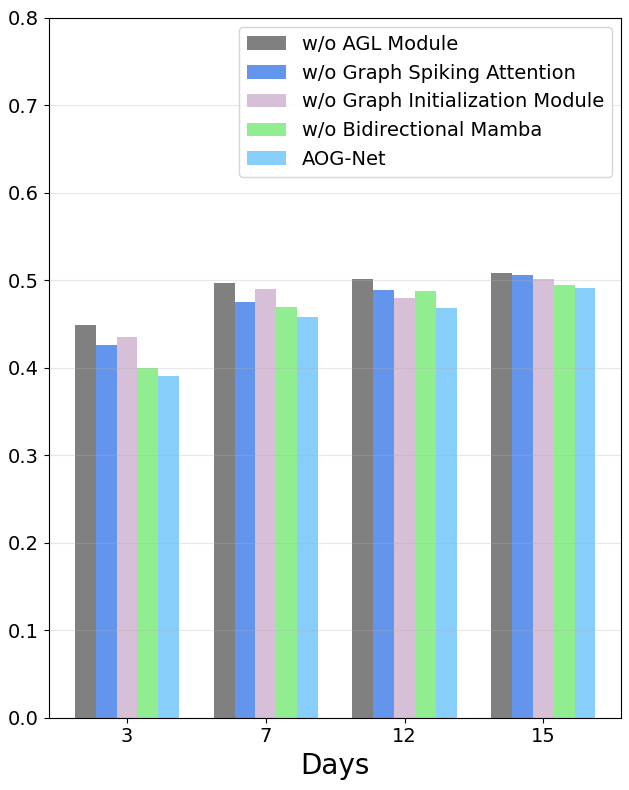}
\vspace{4pt}
\text{\small(b) ECS}
\end{minipage}
\hfill
\begin{minipage}{0.29\textwidth}
\centering
\includegraphics[width=\textwidth]{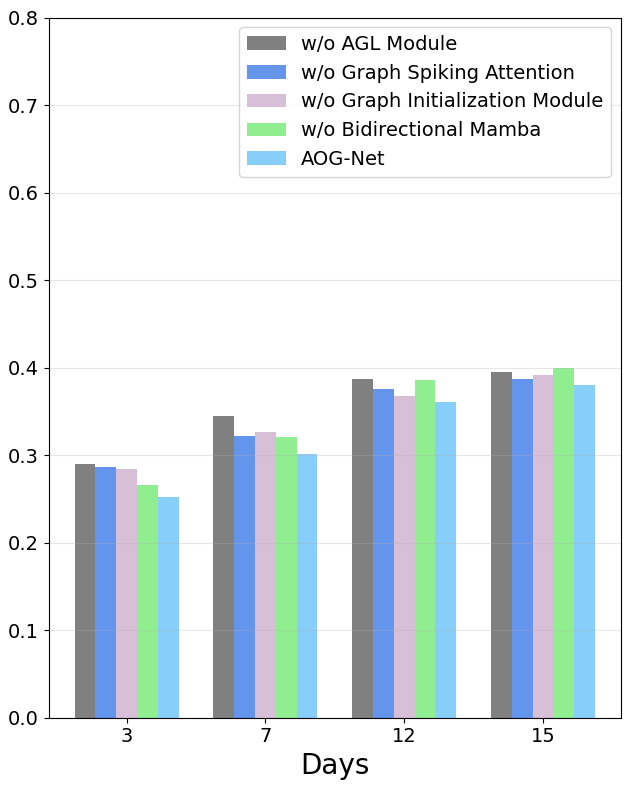}
\vspace{4pt}
\text{\small(c) SCS}
\end{minipage}
\caption{We removed different components of AOG-Net and then conducted the prediction task to support their effectiveness. These figures show the prediction performance comparison of ablation variants on (a) Bohai Sea, (b) ECS and (c) SCS, respectively. The x-axis represents the days, and the y-axis represents the MAE ($^\circ$C).}
\label{fig:Ablation}
\end{figure*}

\begin{table*}
\footnotesize
\centering
  \caption{Ablation results of AOG-Net across the three study regions. The values represent the MAE for different lead times.}
  \label{tab:ablation table}
  \begin{tabular}{c|ccc|ccc|ccc|ccc}
    \toprule
    \multirow{2}{*}{\textbf{Model}} & \multicolumn{3}{c|}{\textbf{Lead Time 3 Days}} & \multicolumn{3}{c|}{\textbf{Lead Time 7 Days}} & \multicolumn{3}{c|}{\textbf{Lead Time 12 Days}} & \multicolumn{3}{c}{\textbf{Lead Time 15 Days}}\\
    \cmidrule{2-13} 
     & \textbf{Bohai} & \textbf{ECS} & \textbf{SCS} & \textbf{Bohai} & \textbf{ECS} & \textbf{SCS} & \textbf{Bohai} & \textbf{ECS} & \textbf{SCS} & \textbf{Bohai} & \textbf{ECS} & \textbf{SCS}\\
    \midrule
    w/o AGL & 0.515 & 0.449 & 0.290 & 0.535 & 0.497 & 0.345 & 0.557 & 0.501 & 0.387 & 0.564 & 0.508 & 0.395 \\
    w/o GSAL & 0.512 & 0.426 & 0.286 & 0.524 & 0.475 & 0.322 & 0.540 & 0.489 & 0.376 & 0.553 & 0.506 & 0.387\\
    w/o GI Module & 0.509 & 0.435 & 0.284 & 0.507 & 0.490 & 0.326 & 0.520 & 0.479 & 0.368 & 0.541 & 0.501 & 0.392\\
    w/o Bidirectional Mamba & 0.490 & 0.399 & 0.266 & 0.506 & 0.469 & 0.321 & 0.527 & 0.487 & 0.386 & 0.533 & 0.494 & 0.399\\
    \rowcolor{bg}AOG-Net & \textbf{0.460} & \textbf{0.390} & \textbf{0.252} & \textbf{0.488} & \textbf{0.458} & \textbf{0.301} & \textbf{0.500} & \textbf{0.468} & \textbf{0.361} & \textbf{0.530} & \textbf{0.491} & \textbf{0.380}\\
  \bottomrule
\end{tabular}
\end{table*}

\begin{figure*}[h!]
\centering
\begin{minipage}{0.45\textwidth}
\centering
\includegraphics[width=\textwidth]{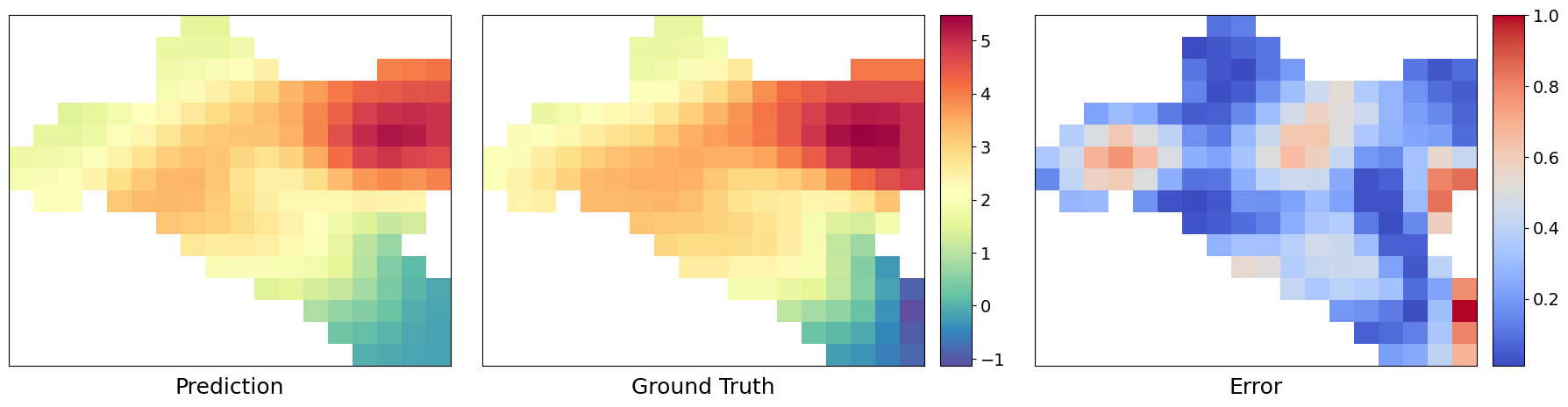}
\end{minipage}
\hfill
\begin{minipage}{0.45\textwidth}
\centering
\includegraphics[width=\textwidth]{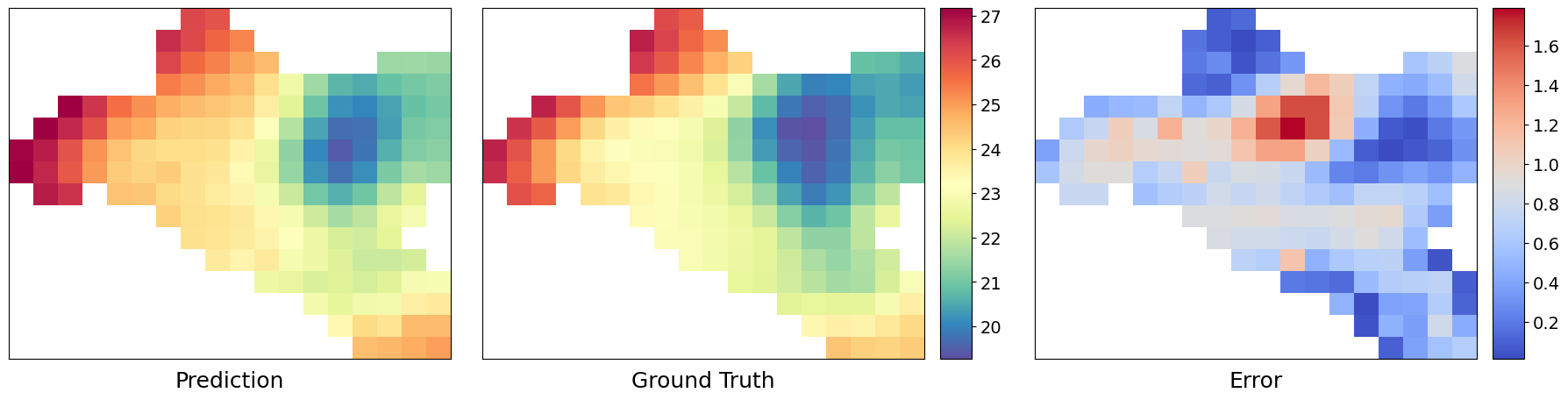}
\end{minipage}
\hfill
\begin{minipage}{0.45\textwidth}
\centering
\includegraphics[width=\textwidth]{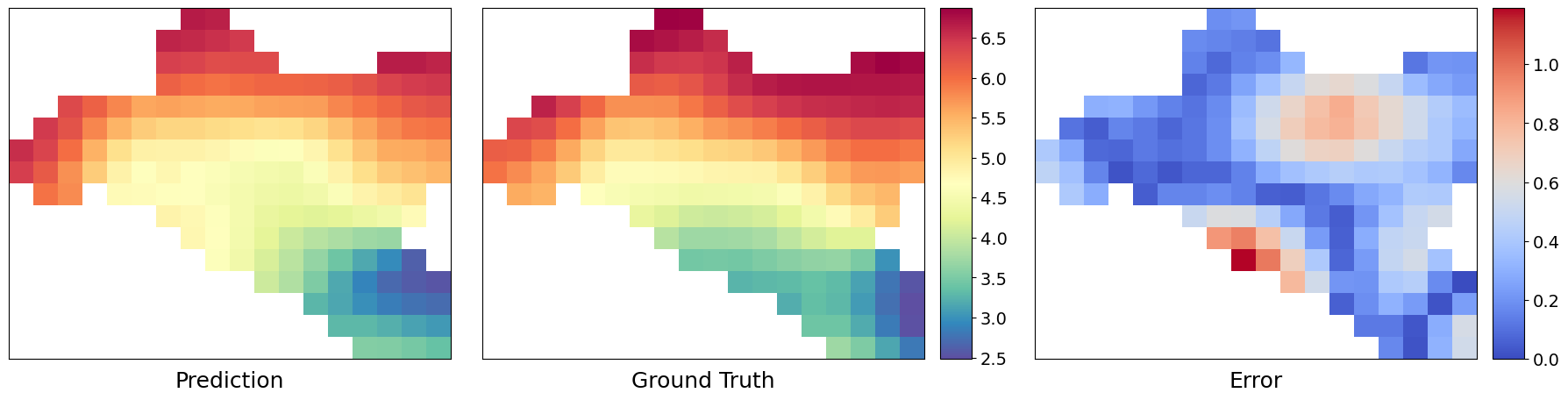}
{\small\text{(a) Bohai in winter}}
\end{minipage}
\hfill
\begin{minipage}{0.45\textwidth}
\centering
\includegraphics[width=\textwidth]{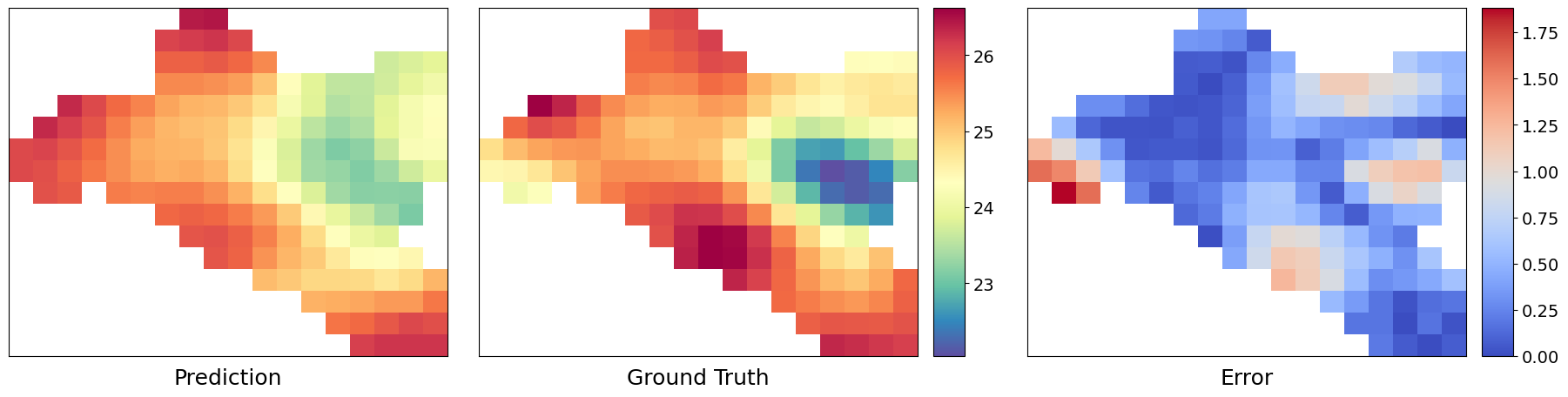}
{\small\text{(b) Bohai in summer}}
\end{minipage}
\caption{Visualization of AOG-Net predictions on Bohai Sea dataset for 15-day SST prediction using 30 days of historical SST observations.}
\label{fig:Visualization_bohai}
\end{figure*}

\begin{figure*}[h!]
\centering
\begin{minipage}{0.45\textwidth}
\centering
\includegraphics[width=\textwidth]{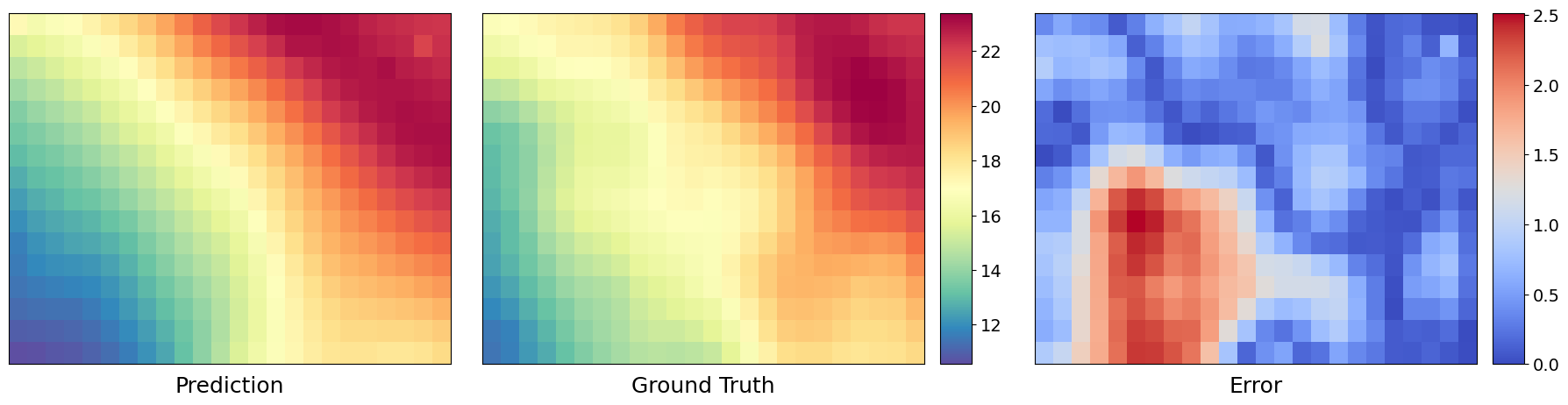}
\end{minipage}
\hfill
\begin{minipage}{0.45\textwidth}
\centering
\includegraphics[width=\textwidth]{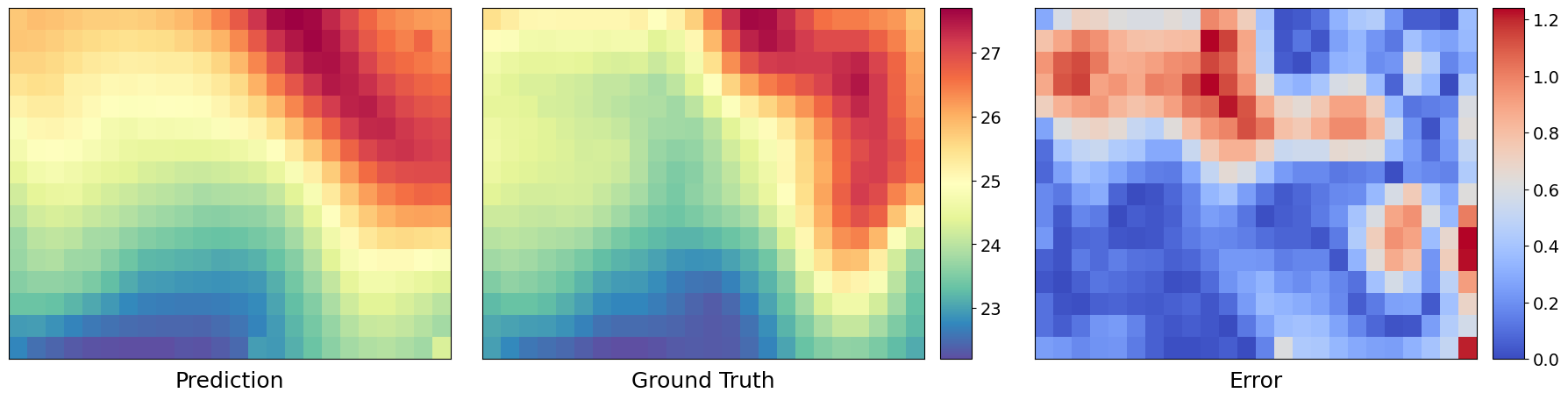}
\end{minipage}
\hfill
\begin{minipage}{0.45\textwidth}
\centering
\includegraphics[width=\textwidth]{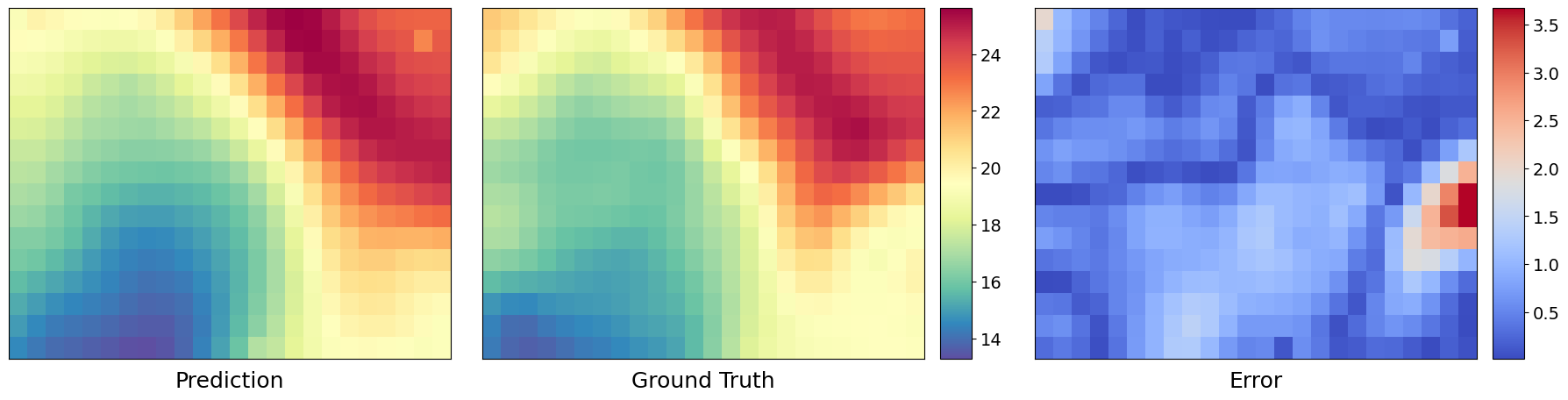}
{\small\text{(a) ECS in winter}}
\end{minipage}
\hfill
\begin{minipage}{0.45\textwidth}
\centering
\includegraphics[width=\textwidth]{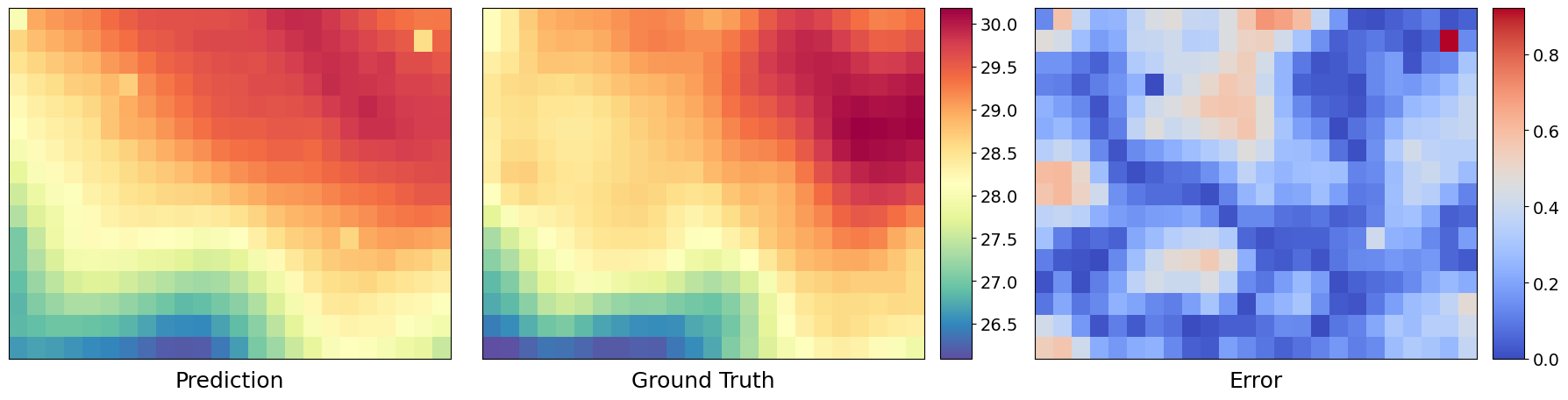}
{\small\text{(b) ECS in summer}}
\end{minipage}
\caption{Visualization of AOG-Net predictions on ECS dataset for 15-day SST prediction using 30 days of historical SST observations.}
\label{fig:Visualization_ECS}
\end{figure*}

\begin{figure*}[h!]
\centering
\begin{minipage}{0.45\textwidth}
\centering
\includegraphics[width=\textwidth]{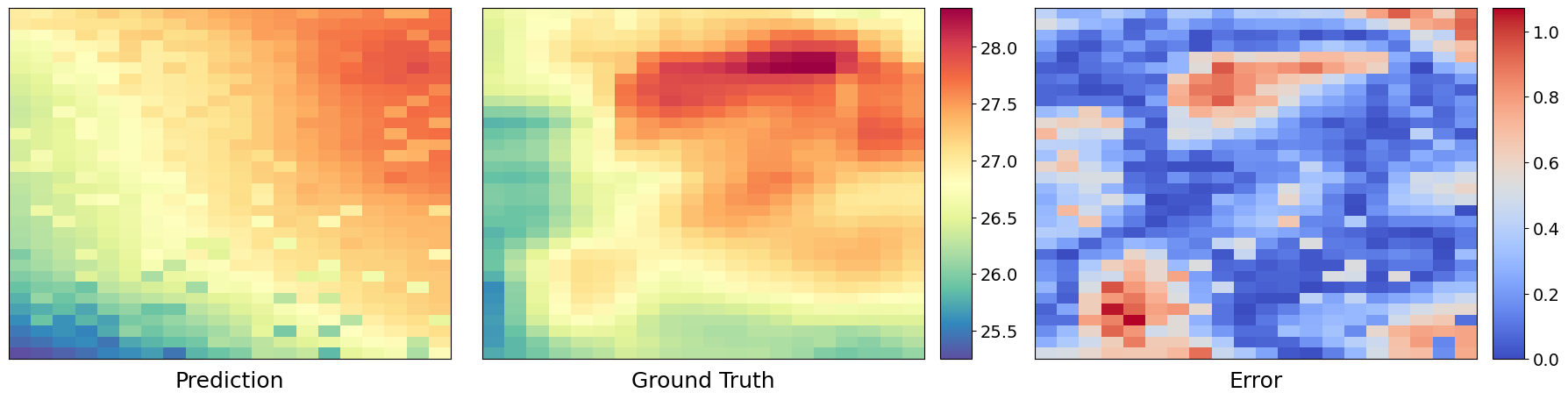}
\end{minipage}
\hfill
\begin{minipage}{0.45\textwidth}
\centering
\includegraphics[width=\textwidth]{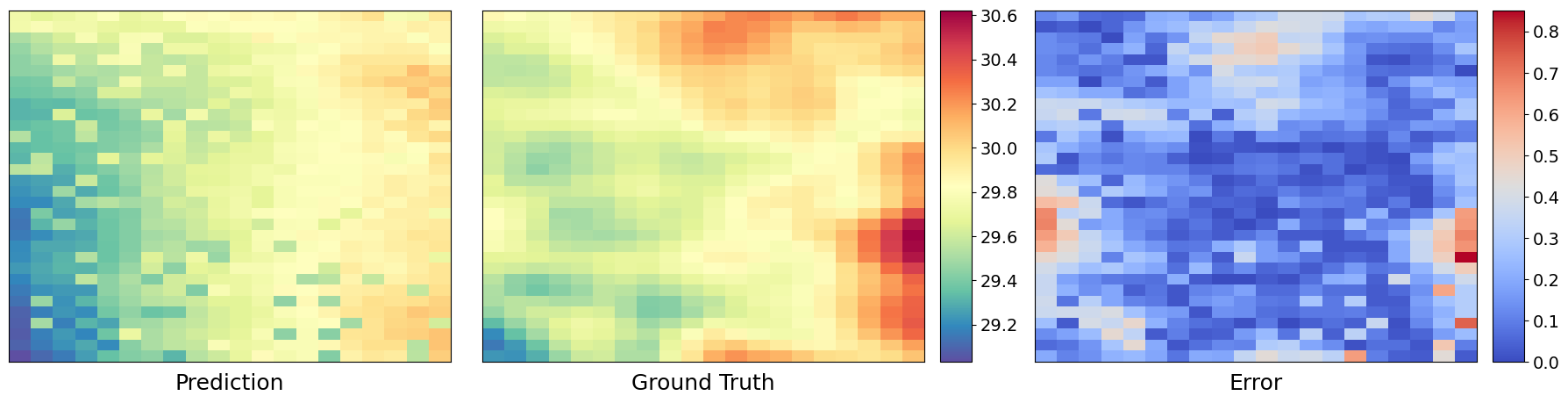}
\end{minipage}
\hfill
\begin{minipage}{0.45\textwidth}
\centering
\includegraphics[width=\textwidth]{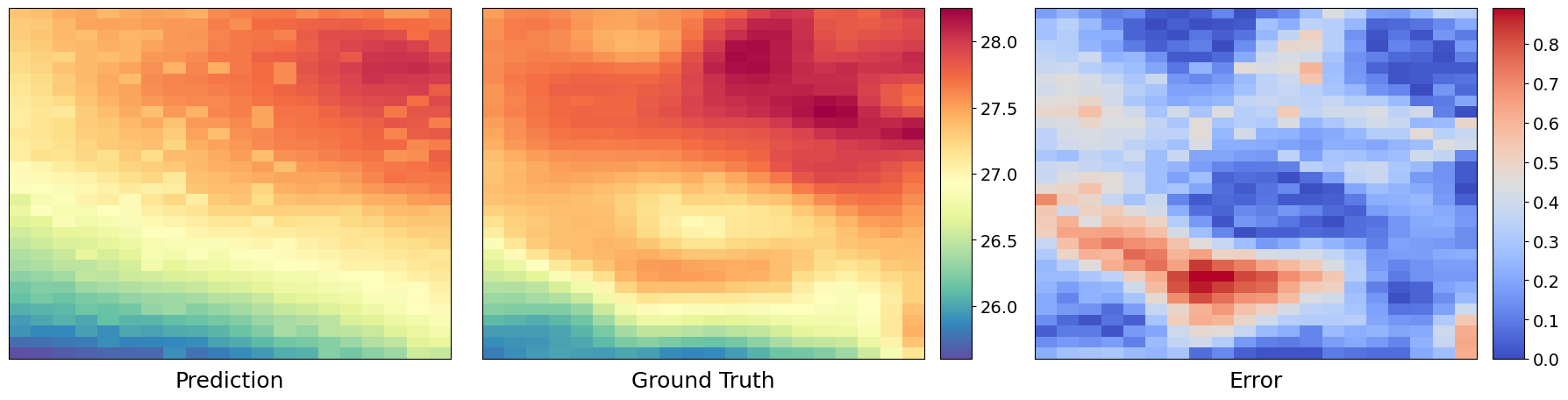}
{\small\text{(a) SCS in winter}}
\end{minipage}
\hfill
\begin{minipage}{0.45\textwidth}
\centering
\includegraphics[width=\textwidth]{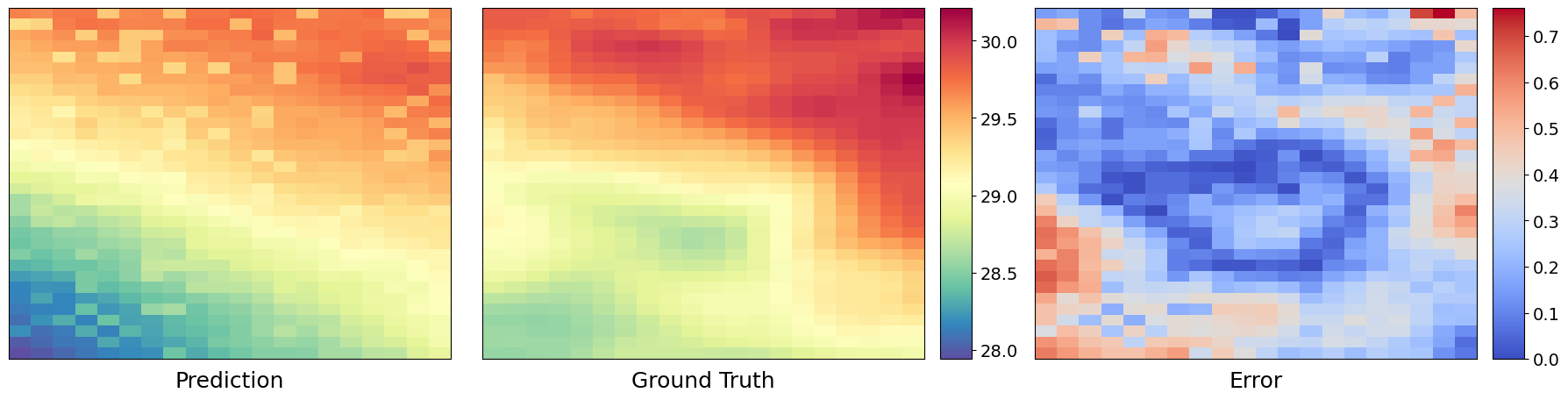}
{\small\text{(b) SCS in summer}}
\end{minipage}
\caption{Visualization of AOG-Net predictions on SCS dataset for 15-day SST prediction using 30 days of historical SST observations.}
\label{fig:Visualization_SCS}
\end{figure*}

\begin{figure*}[t!] 
\centering
\begin{minipage}{0.31\textwidth}
\centering
\includegraphics[width=\textwidth]{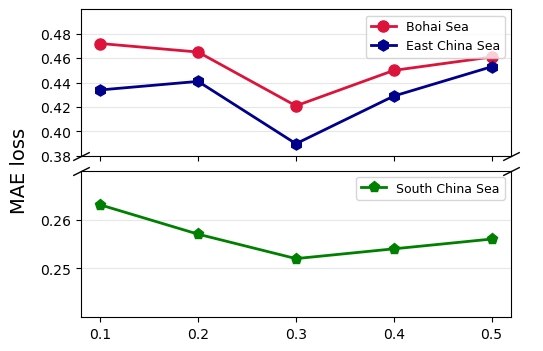}
\vspace{4pt} 
\text{\small (a)}
\end{minipage}
\hfill
\begin{minipage}{0.31\textwidth}
\centering
\includegraphics[width=\textwidth]{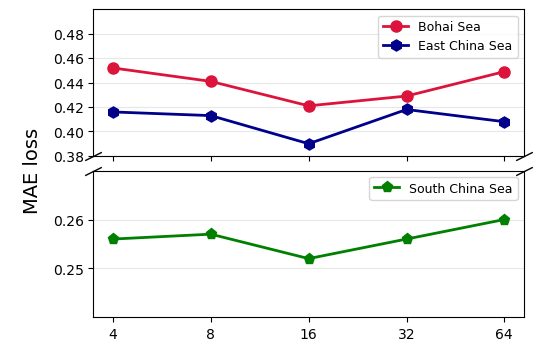}
\vspace{4pt}
\text{\small (b)}
\end{minipage}
\hfill
\begin{minipage}{0.31\textwidth}
\centering
\includegraphics[width=\textwidth]{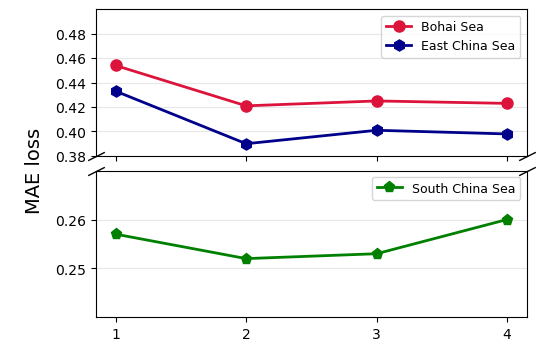}
\vspace{4pt}
\text{\small (c)}
\end{minipage}
\caption{Effect of different parameters on the AOG-Net on each dataset. (a) GSAL firing threshold $\mu$. (b) Mamba hidden state dimensions. (c)Number of Mamba blocks.}
\label{fig:sensetive}
\end{figure*}

\subsection{Ablation Study}
To evaluate the effectiveness of the key components in our method, we conduct a detailed ablation study on AOG-Net by removing individual components to obtain model variants.

\begin{enumerate}
    \item w/o AGL Module: We remove the AGL module to evaluate the contribution of adaptive graph learning.
    \item w/o GSAL: We replace the Graph Spiking Attention in the AGL module with a standard GAT.
    \item w/o GI Module: We remove the GI module and learned the graph using simple similarity.
    \item w/o Bidirectional Mamba: We replace the bidirectional Mamba with a unidirectional Mamba.
\end{enumerate}

To validate the results of the ablation study, we conducted comparative experiments on datasets of Bohai Sea, ECS and SCS. The experimental results are shown in Fig.~\ref{fig:Ablation} and Table \ref{tab:ablation table}. The experimental results lead to the following observations:
\begin{enumerate}
    \item The performance degradation of w/o AGL Module is the most severe in almost all cases. This highlights the importance of spatial structure modeling and supports the effectiveness of the AGL Module.
    \item The performance degradation of w/o Bidirectional Mamba is particularly pronounced in SCS. The larger spatial scale and more complex spatiotemporal variability of SCS may make temporal modeling more challenging, which may explain why the model exhibits a more significant performance decline in SCS.
    \item All ablation variants in which modules related to spatial feature extraction were removed, exhibit more pronounced performance degradation on the 3-day short-term prediction task. Since the time series in this task is relatively short, the model's ability to extract spatial information accounts for a larger proportion of its impact on prediction accuracy. Consequently, models with the relevant modules removed show a notable decline in performance.
    \item All ablation variants in which modules related to spatial feature extraction were removed, exhibit significantly greater performance degradation in Bohai Sea than that in ECS and SCS. Since Bohai Sea has the fewest nodes and the simplest structure, the model can more easily extract spatial features that accurately reflect the spatial information of the sea area, thereby effectively improving prediction accuracy. Compared with ECS and SCS, the spatial learning module plays a greater role in Bohai Sea. Therefore, after removing the relevant modules, the SST task results for Bohai Sea show a clear overall decline.
\end{enumerate}

\subsection{Parameter Sensitivity Analysis}
To optimize the model hyperparameters, we conducted sensitivity analyses on three critical settings: the GSAL firing threshold $\mu$, the hidden state dimension of the Mamba block, and the number of Mamba blocks. All experiments were performed on the three study regions, and the results are reported in Fig. \ref{fig:sensetive}. AOG-Net achieves the best performance at a threshold value of 0.3 across all three regions. Lower thresholds introduce noisy connections that degrade forecasting accuracy, while higher thresholds excessively sparsify the graph and discard meaningful dependencies. We also tested hidden dimensions ranging from 8 to 64. The results indicate that a hidden dimension of 16 yields the best performance; smaller dimensions limit the representational capacity of the model, whereas larger dimensions may lead to overfitting given the scale of the dataset. We further evaluated configurations with 1, 2, 3, and 4 Mamba blocks. Using a single Mamba block results in suboptimal performance, suggesting that deeper state-space modeling is beneficial. However, increasing the number of blocks beyond 2 yields no significant improvement, indicating that two blocks provide a favorable trade-off between model capacity and computational efficiency.

These sensitivity analyses confirm that AOG-Net performs robustly over a reasonable range of hyperparameter choices and that the selected default settings are well justified.

\begin{table}[h!]
\footnotesize
\centering
  \caption{Time and memory consumption of the Graph Initialization Module and Adaptive Graph Learning Module with different numbers of nodes.}
  \label{tab:time_memory}
  \begin{tabular}{lcc}
    \toprule
    \makecell{\textbf{Number} \\ \textbf{of Nodes}} & \makecell{\textbf{Peak Memory} \\ \textbf{Usage (MB)}} & \makecell{\textbf{Time per Epoch (s)} \\ \textbf{(GeForce RTX 4090)}}\\
    \midrule
    640 & 163.97 & 34.51\\
    1000 & 345.04 & 40.69\\
    2000 & 1227.52 & 72.65\\
  \bottomrule
\end{tabular}
\end{table}

\begin{table}[h!]
\footnotesize
\centering
  \caption{Parameters and training time of different models on Bohai sea}
  \label{tab:Complexity}
  \begin{tabular}{lcc}
    \toprule
    \textbf{Model} & \textbf{Parameters} & \makecell{\textbf{Training Time} \\ \textbf{(GeForce RTX 4090)}}\\
    \midrule
    LSTM-Adaboost & 0.456m & N/A\\
    CGMP & 0.125m & N/A\\
    MGCN & 0.291m & N/A\\
    EAGCN & 0.751m & N/A\\
    HiGRN & 0.479m & N/A\\
    ASTGRN & 0.374m & N/A\\
    STDMamba & 0.959m & 76 min \\
    \rowcolor{bg} AOG-Net & 0.784m & 71 min \\
  \bottomrule
\end{tabular}
\end{table}

\subsection{Complexity Analysis}
To evaluate the scalability of the adaptive graph learning module, we conducted experiments with varying numbers of ocean grid nodes: 640, 1000, and 2000. For each configuration, we measured the average time consumption per epoch and the peak GPU memory usage of the graph initialization module and adaptive graph learning Module during training. All experiments were performed on the same hardware platform with an identical software environment. The results are summarized in Table \ref{tab:time_memory}. The time per epoch and memory consumption increase with the number of nodes. Even at 2000 nodes, the resource consumption remains within practical limits.

Table \ref{tab:Complexity} presents the number of trainable parameters and training time of several representative models on Bohai Sea prediction task. Due to the need to process complex graph structures, the AOG-Net model has a larger number of parameters than most models. The larger parameter count may partly reflect the additional graph learning components used by AOG-Net, which contributes to its better empirical performance. It is worth noting that compared with STDMamba, the best-performing baseline, the AOG-Net model has fewer parameters and shorter training time while achieving better performance, suggesting a favorable trade-off between accuracy and computational cost.

\section{Conclusion}

In this paper, we proposed AOG-Net, an Adaptive Ocean Graph Learning and Bidirectional Mamba Network for SST forecasting. AOG-Net addresses SST prediction by jointly modeling spatial dependencies among ocean grids and temporal dependencies in historical SST sequences. Specifically, it learns an initial ocean graph from SST similarity, adaptively refines the graph structure with graph spiking attention, extracts spatial representations through graph convolution, and models temporal dynamics with a Bidirectional Mamba module. Experiments on three real-world NOAA OI-SST datasets, covering the Bohai Sea, East China Sea, and South China Sea, show that AOG-Net consistently outperforms representative temporal, spatial, and spatiotemporal baselines across multiple forecasting horizons, with particularly clear advantages in long-term prediction. These results demonstrate the effectiveness of adaptive ocean graph learning and bidirectional temporal modeling for SST forecasting. Meanwhile, the gains on short-term prediction tasks are relatively limited, suggesting that short-horizon SST forecasting may require more fine-grained local temporal modeling. In future work, we will further improve the temporal module and enhance feature extraction for short historical sequences.

\bibliographystyle{IEEEtran}
\bibliography{ref}

@InProceedings{li26cvpr,
    author    = {Li, Qixiu and Zhu, Xiang and Li, Xiaoyong and Xu, Xiaolong},
    title     = {PhyOceanCast: Global Ocean Forecasting with Physics-Informed Diffusion},
    booktitle = {Proceedings of the IEEE/CVF Conference on Computer Vision and Pattern Recognition (CVPR)},
    month     = {June},
    year      = {2026},
    pages     = {23652-23662}}

@article{terhaar25,
  title={Record sea surface temperature jump in 2023--2024 unlikely but not unexpected},
  author={Terhaar, Jens and Burger, Friedrich A and Vogt, Linus and Fr{\"o}licher, Thomas L and Stocker, Thomas F},
  journal={Nature},
  volume={639},
  number={8056},
  pages={942--946},
  year={2025}}

@article{du24sa,
  title={The massive 2016 marine heatwave in the Southwest Pacific: An “El Ni{\~n}o--Madden-Julian Oscillation” compound event},
  author={Dutheil, Cyril and Lal, Shilpa and Lengaigne, Matthieu and Cravatte, Sophie and Menk{\`e}s, Christophe and Receveur, Aurore and B{\"o}rgel, Florian and Gr{\"o}ger, Matthias and Houlbreque, Fanny and Le Gendre, Romain and others},
  journal={Science Advances},
  volume={10},
  number={41},
  pages={1--11},
  year={2024}}

@article{guan2026weak,
  title={Weak self-induced cooling of tropical cyclones amid fast sea surface warming},
  author={Guan, Shoude and Huang, Mengya and Cai, Wenju and Zhang, Zhengguang and Lin, II and Kim, Hyun-Sook and Zhou, Lei and Lin, Xiaopei and Xu, Zhao and Jin, Fei-Fei and others},
  journal={Nature Geoscience},
  pages={1--6},
  year={2026}}

@article{cui25,
  title={Forecasting the eddying ocean with a deep neural network},
  author={Cui, Yingzhe and Wu, Ruohan and Zhang, Xiang and Zhu, Ziqi and Liu, Bo and Shi, Jun and Chen, Junshi and Liu, Hailong and Zhou, Shenghui and Su, Liang and others},
  journal={Nature Communications},
  volume={16},
  number={1},
  pages={2268},
  year={2025}}

@article{sh05roms,
  title={The regional oceanic modeling system (ROMS): A split-explicit, free-surface, topography-following-coordinate oceanic model},
  author={Shchepetkin, Alexander F. and McWilliams, James C.},
  journal={Ocean Modelling},
  volume={9},
  number={4},
  pages={347--404},
  year={2005}
}

@manual{madec17nemo,
  title={NEMO ocean engine},
  author={Madec, Gurvan and the NEMO System Team},
  year={2017},
  institution={Institut Pierre-Simon Laplace},
  note={NEMO ocean engine documentation}
}

@article{zjl25tgrs,
  author={Zhang, Jialiang and Gao, Feng and Gan, Yanhai and Dong, Junyu and Du, Qian},
  journal={IEEE Transactions on Geoscience and Remote Sensing}, 
  title={Frequency-Compensated Network for Daily Arctic Sea Ice Concentration Prediction}, 
  year={2025},
  volume={63},
  pages={1-15}}

@article{ljx26jstars,
  author={Li, Jinxin and Li, Yanxu and Gao, Feng and Gan, Yanhai and Dong, Junyu},
  journal={IEEE Journal of Selected Topics in Applied Earth Observations and Remote Sensing}, 
  title={OceanGraph: Adaptive Mesh-Grid Coupling for Multiscale Ocean State Prediction}, 
  year={2026},
  pages={1-15}}

@article{gf26mamba,
  author={Gao, Feng and Gong, Zheng and Liu, Wenli and Gan, Yanhai and Zheng, Zhuoran and Dong, Junyu and Du, Qian},
  journal={IEEE Transactions on Geoscience and Remote Sensing}, 
  title={Frequency-Enhanced Hilbert Scanning Mamba for Short-Term Arctic Sea Ice Concentration Prediction}, 
  year={2026},
  volume={64},
  pages={1-12}}

@article{cwk25tgrs,
  author={Chen, Wankun and Gao, Feng and Gan, Yanhai and Cao, Jingchao and Dong, Junyu and Du, Qian},
  journal={IEEE Transactions on Geoscience and Remote Sensing}, 
  title={Wavelet-Assisted Mamba for Satellite-Derived Sea Surface Temperature Super-Resolution}, 
  year={2025},
  volume={63},
  pages={1-12}}

@article{cao2018brits,
  title={Brits: Bidirectional recurrent imputation for time series},
  author={Cao, Wei and Wang, Dong and Li, Jian and Zhou, Hao and Li, Lei and Li, Yitan},
  journal={Advances in neural information processing systems},
  volume={31},
  year={2018}
}

@inproceedings{lai2018modeling,
  title={Modeling long-and short-term temporal patterns with deep neural networks},
  author={Lai, Guokun and Chang, Wei-Cheng and Yang, Yiming and Liu, Hanxiao},
  booktitle={The 41st international ACM SIGIR conference on research \& development in information retrieval},
  pages={95--104},
  year={2018}
}

@article{rangapuram2018deep,
  title={Deep state space models for time series forecasting},
  author={Rangapuram, Syama Sundar and Seeger, Matthias W and Gasthaus, Jan and Stella, Lorenzo and Wang, Yuyang and Januschowski, Tim},
  journal={Advances in neural information processing systems},
  volume={31},
  year={2018}
}

@article{raj2022ardho,
  title={ArDHO-deep RNN: autoregressive deer hunting optimization based deep recurrent neural network in investigating atmospheric and oceanic parameters},
  author={Raj, Sundeep and Tripathi, Sandesh and Tripathi, KC},
  journal={Multimedia Tools and Applications},
  volume={81},
  number={6},
  pages={7561--7588},
  year={2022},
  publisher={Springer}
}

@article{wang2025graph,
  title={Graph spiking attention network: Sparsity, efficiency and robustness},
  author={Wang, Beibei and Jiang, Bo and Tang, Jin and Bai, Lu and Luo, Bin},
  journal={IEEE Transactions on Pattern Analysis and Machine Intelligence},
  year={2025},
  publisher={IEEE}
}

@article{zhang2017prediction,
  title={Prediction of sea surface temperature using long short-term memory},
  author={Zhang, Qin and Wang, Hui and Dong, Junyu and Zhong, Guoqiang and Sun, Xin},
  journal={IEEE geoscience and remote sensing letters},
  volume={14},
  number={10},
  pages={1745--1749},
  year={2017},
  publisher={IEEE}
}

@article{guo2022prediction,
  title={Prediction of sea surface temperature by combining interdimensional and self-attention with neural networks},
  author={Guo, Xing and He, Jianghai and Wang, Biao and Wu, Jiaji},
  journal={Remote Sensing},
  volume={14},
  number={19},
  pages={4737},
  year={2022},
  publisher={MDPI}
}

@article{xiao2019short,
  title={Short and mid-term sea surface temperature prediction using time-series satellite data and LSTM-AdaBoost combination approach},
  author={Xiao, Changjiang and Chen, Nengcheng and Hu, Chuli and Wang, Ke and Gong, Jianya and Chen, Zeqiang},
  journal={Remote Sensing of Environment},
  volume={233},
  pages={111358},
  year={2019},
  publisher={Elsevier}
}

@article{xie2019adaptive,
  title={An adaptive scale sea surface temperature predicting method based on deep learning with attention mechanism},
  author={Xie, Jiang and Zhang, Jiyuan and Yu, Jie and Xu, Lingyu},
  journal={IEEE Geoscience and Remote Sensing Letters},
  volume={17},
  number={5},
  pages={740--744},
  year={2019},
  publisher={IEEE}
}

@article{ham2019deep,
  title={Deep learning for multi-year ENSO forecasts},
  author={Ham, Yoo-Geun and Kim, Jeong-Hwan and Luo, Jing-Jia},
  journal={Nature},
  volume={573},
  number={7775},
  pages={568--572},
  year={2019},
  publisher={Nature Publishing Group UK London}
}

@article{zheng2020purely,
  title={Purely satellite data--driven deep learning forecast of complicated tropical instability waves},
  author={Zheng, Gang and Li, Xiaofeng and Zhang, Rong-Hua and Liu, Bin},
  journal={Science advances},
  volume={6},
  number={29},
  pages={eaba1482},
  year={2020},
  publisher={American Association for the Advancement of Science}
}

@article{zhang2021sea,
  title={Sea surface temperature prediction with memory graph convolutional networks},
  author={Zhang, Xiaoyu and Li, Yongqing and Frery, Alejandro C and Ren, Peng},
  journal={IEEE Geoscience and Remote Sensing Letters},
  volume={19},
  pages={1--5},
  year={2021},
  publisher={IEEE}
}

@article{xingjian2015convolutional,
  title={Convolutional lstm network: A machine learning approach for precipitation nowcasting},
  author={Xingjian, SHI},
  journal={Advances in neural information processing systems},
  volume={28},
  pages={1},
  year={2015}
}

@article{xiao2019spatiotemporal,
  title={A spatiotemporal deep learning model for sea surface temperature field prediction using time-series satellite data},
  author={Xiao, Changjiang and Chen, Nengcheng and Hu, Chuli and Wang, Ke and Xu, Zewei and Cai, Yaping and Xu, Lei and Chen, Zeqiang and Gong, Jianya},
  journal={Environmental Modelling \& Software},
  volume={120},
  pages={104502},
  year={2019},
  publisher={Elsevier}
}

@article{xie2021evolving,
  title={An evolving sea surface temperature predicting method based on multidimensional spatiotemporal influences},
  author={Xie, Jiang and Ouyang, Jiaming and Zhang, Jiyuan and Jin, Baogang and Shi, Suixiang and Xu, Lingyu},
  journal={IEEE Geoscience and Remote Sensing Letters},
  volume={19},
  pages={1--5},
  year={2021},
  publisher={IEEE}
}

@article{peng2023enhanced,
  title={Enhanced adaptive graph convolutional network for long-term fine-grained SST prediction},
  author={Peng, Han and Jin, Chang and Li, Wengen and Guan, Jihong},
  journal={IEEE Journal of Selected Topics in Applied Earth Observations and Remote Sensing},
  volume={16},
  pages={7968--7978},
  year={2023},
  publisher={IEEE}
}

@article{zhang2023csacl,
  title={CSACL: A channel spatial attention convolutional LSTM model for short-term sea surface temperature prediction},
  author={Zhang, Zongwei and Tan, Aidi and Lin, Lianlei and Wang, Junkai and Gao, Sheng and Zhao, Hanqing},
  journal={IEEE Geoscience and Remote Sensing Letters},
  volume={21},
  pages={1--5},
  year={2023},
  publisher={IEEE}
}

@article{yang2023higrn,
  title={HiGRN: a hierarchical graph recurrent network for global sea surface temperature prediction},
  author={Yang, Hanchen and Li, Wengen and Hou, Siyun and Guan, Jihong and Zhou, Shuigeng},
  journal={ACM Transactions on Intelligent Systems and Technology},
  volume={14},
  number={4},
  pages={1--19},
  year={2023},
  publisher={ACM New York, NY}
}

@article{zhao2024adaptive,
  title={Adaptive spatio-temporal graph recurrent network for sea surface temperature forecasting},
  author={Zhao, Xingyu and Wang, Zhongyu and Zhang, Zhihao and Lu, Fangbo and Yu, Yanwei and Dong, Junyu},
  journal={IEEE Transactions on Geoscience and Remote Sensing},
  year={2024},
  publisher={IEEE}
}

@article{jiang2025stdmamba,
  title={STDMamba: Spatio-Temporal Decomposition Mamba for Long-Term Fine-Grained SST Prediction},
  author={Jiang, Xudong and Wang, Shuyu and Li, Wengen and Yang, Hanchen and Guan, Jihong and Zhang, Yichao and Zhou, Shuigeng},
  journal={IEEE Transactions on Geoscience and Remote Sensing},
  year={2025},
  publisher={IEEE}
}

@article{repelli2004statistical,
  title={Statistical prediction of sea-surface temperature over the tropical Atlantic},
  author={Repelli, Carlos Alberto and Nobre, Paulo},
  journal={International Journal of Climatology},
  volume={24},
  number={1},
  pages={45--55},
  year={2004},
  publisher={Chichester; New York: Wiley, 1989-}
}

@article{storto2014cmcc,
  title={The CMCC Global Ocean Physical Reanalysis System (C-GLORS) version 3.1: configuration and basic validation.},
  author={Storto, A and Masina, S},
  year={2014}
}

@article{storto2016evaluation,
  title={Evaluation of the CMCC eddy-permitting global ocean physical reanalysis system (C-GLORS, 1982--2012) and its assimilation components},
  author={Storto, Andrea and Masina, Simona and Navarra, Antonio},
  journal={Quarterly Journal of the Royal Meteorological Society},
  volume={142},
  number={695},
  pages={738--758},
  year={2016},
  publisher={Wiley Online Library}
}

@article{shchepetkin2005regional,
  title={The regional oceanic modeling system (ROMS): a split-explicit, free-surface, topography-following-coordinate oceanic model},
  author={Shchepetkin, Alexander F and McWilliams, James C},
  journal={Ocean modelling},
  volume={9},
  number={4},
  pages={347--404},
  year={2005},
  publisher={Elsevier}
}

@article{liu2020modeling,
  title={A modeling study of estuarine--shelf circulation using a composite tidal and subtidal open boundary condition},
  author={Liu, Zhiqiang and Gan, Jianping},
  journal={Ocean Modelling},
  volume={147},
  pages={101563},
  year={2020},
  publisher={Elsevier}
}

@article{pullen2017coupled,
  title={Coupled ocean-atmosphere forecasting at short and medium time scales},
  author={Pullen, Julie and Allard, Richard and Seo, Hyodae and Miller, Arthur J and Chen, Shuyi and Pezzi, Luciano Ponzi and Smith, Travis and Chu, Philip and Alves, Jos{\'e} and Caldeira, Rui},
  year={2017}
}

@article{xue2000enso,
  title={ENSO prediction with Markov models: The impact of sea level},
  author={Xue, Yan and Leetmaa, Ants and Ji, Ming},
  journal={Journal of Climate},
  volume={13},
  number={4},
  pages={849--871},
  year={2000}
}

@article{chen2022hybrid,
  title={A hybrid ARIMA-GABP model for predicting sea surface temperature},
  author={Chen, Xiangyi and Li, Qinrou and Zeng, Xianghai and Zhang, Chuyi and Xu, Guangjun and Wang, Guancheng},
  journal={Electronics},
  volume={11},
  number={15},
  pages={2359},
  year={2022},
  publisher={MDPI}
}

@article{laepple2007five,
  title={Five year ahead prediction of Sea Surface Temperature in the Tropical Atlantic: a comparison between IPCC climate models and simple statistical methods},
  author={Laepple, Thomas and Jewson, Stephen},
  journal={arXiv preprint physics/0701165},
  year={2007}
}

@inproceedings{lins2010sea,
  title={Sea surface temperature prediction via support vector machines combined with particle swarm optimization},
  author={Lins, ID and Moura, M and Silva, M and Droguett, E and Veleda, D and Araujo, M and Jacinto, C},
  booktitle={Proceedings of the 10th international probabilistic safety assessment \& management conference},
  pages={16--29},
  year={2010},
  organization={Academia}
}

@article{lins2013prediction,
  title={Prediction of sea surface temperature in the tropical Atlantic by support vector machines},
  author={Lins, Isis Didier and Araujo, Moacyr and das Chagas Moura, M{\'a}rcio and Silva, Marcus Andr{\'e} and Droguett, Enrique L{\'o}pez},
  journal={Computational Statistics \& Data Analysis},
  volume={61},
  pages={187--198},
  year={2013},
  publisher={Elsevier}
}

@inproceedings{gu2024mamba,
  title={Mamba: Linear-time sequence modeling with selective state spaces},
  author={Gu, Albert and Dao, Tri},
  booktitle={First conference on language modeling},
  year={2024}
}

@article{kipf2016semi,
  title={Semi-supervised classification with graph convolutional networks},
  author={Kipf, TN},
  journal={arXiv preprint arXiv:1609.02907},
  year={2016}
}

@article{ye2023graph,
  title={Graph convolutional network-assisted SST and Chl-a prediction with multicharacteristics modeling of spatio-temporal evolution},
  author={Ye, Min and Li, Bohan and Nie, Jie and Wen, Qi and Wei, Zhiqiang and Yang, Lie-Liang},
  journal={IEEE Transactions on Geoscience and Remote Sensing},
  volume={61},
  pages={1--14},
  year={2023},
  publisher={IEEE}
}

@article{xu2026diffusion,
  title={Diffusion Models for Hyperspectral Image Superresolution: From noise prediction to direct image prediction},
  author={Xu, Yinghao and Sun, Jihong and Ren, Peng},
  journal={IEEE Geoscience and Remote Sensing Magazine},
  year={2026},
  publisher={IEEE}
}

@article{liu2024geometry,
  title={Geometry-enhanced attentive multi-view stereo for challenging matching scenarios},
  author={Liu, Yimei and Cai, Qing and Wang, Congcong and Yang, Jian and Fan, Hao and Dong, Junyu and Chen, Sheng},
  journal={IEEE Transactions on Circuits and Systems for Video Technology},
  volume={34},
  number={8},
  pages={7401--7416},
  year={2024},
  publisher={IEEE}
}

\end{document}